\documentclass[]{externalized}
\usepackage[T1]{fontenc}
\usepackage[utf8]{inputenc}
\usepackage{microtype}
\usepackage{inconsolata}
\usepackage{graphicx}
\usepackage{hyperref}
\usepackage{url}
\usepackage{booktabs}
\usepackage{amsfonts}
\usepackage{amsmath}
\usepackage{amssymb}
\usepackage{amsthm}
\usepackage{mathtools}
\usepackage{enumitem}
\usepackage{multirow}
\usepackage{subcaption}
\usepackage{xcolor}
\usepackage{listings}
\usepackage{natbib}
\usepackage{multicol}
\usepackage{pifont}
\usepackage{xspace}
\usepackage{wrapfig}
\AtBeginDocument{%
  \providecommand\BibTeX{{%
    \normalfont B\kern-0.5em{\scshape i\kern-0.25em b}\kern-0.8em\TeX}}}

\makeatletter
\DeclareRobustCommand\onedot{\futurelet\@let@token\@onedot}
\def\@onedot{\ifx\@let@token.\else.\null\fi}

\makeatother

\definecolor{codegreen}{rgb}{0,0.6,0}
\definecolor{codegray}{rgb}{0.5,0.5,0.5}
\definecolor{codepurple}{rgb}{0.58,0,0.82}
\definecolor{backcolour}{rgb}{0.95,0.95,0.92}

\lstdefinestyle{mystyle}{
  backgroundcolor=\color{backcolour},
  commentstyle=\color{codegreen},
  keywordstyle=\color{magenta},
  numberstyle=\tiny\color{codegray},
  stringstyle=\color{codepurple},
  basicstyle=\ttfamily\footnotesize,
  breakatwhitespace=false,
  breaklines=true,
  captionpos=b,
  keepspaces=true,
  numbers=left,
  numbersep=5pt,
  showspaces=false,
  showstringspaces=false,
  showtabs=false,
  tabsize=2
}

\usepackage{amsmath,amsfonts}
\usepackage{array}
\usepackage{textcomp}
\usepackage{stfloats}
\usepackage{url}
\usepackage{verbatim}
\usepackage{graphicx}
\usepackage{pifont}

\usepackage{amsthm}

\usepackage{booktabs}
\usepackage{multirow}
\usepackage{lipsum}
\usepackage{hyperref}
\usepackage{breakurl}

\usepackage[edges]{forest}
\definecolor{hidden-draw}{RGB}{20,68,106}
\definecolor{hidden-pink}{RGB}{255,245,247}
\usepackage[framemethod=tikz]{mdframed}
\usepackage{subcaption}
\usepackage{soul}
\usepackage{times}
\usepackage{tabularx}
\usepackage{float}
\usepackage{xcolor} 
\usepackage{latexsym}
\usepackage{bbm}
\usepackage{amsfonts}
\usepackage{dsfont}
\usepackage{graphicx}
\usepackage{caption}
\usepackage{subcaption}
\usepackage{colortbl}
\definecolor{lightgray}{gray}{0.9}
\definecolor{lightgreen}{rgb}{0.9, 1, 0.9}
\usepackage{microtype}
\usepackage{inconsolata}
\usepackage{amsmath,amsfonts,bm}

\def\eqref#1{equation~\ref{#1}}
\def\1{\bm{1}}

\DeclareMathAlphabet{\mathsfit}{\encodingdefault}{\sfdefault}{m}{sl}
\SetMathAlphabet{\mathsfit}{bold}{\encodingdefault}{\sfdefault}{bx}{n}

\usepackage{caption}
\usepackage{tikz}
\usetikzlibrary{arrows.meta,positioning}
\setlist{nosep,leftmargin=*} 

\usepackage{tikz}
\usetikzlibrary{fadings}
\usetikzlibrary{mindmap,trees}
\usetikzlibrary{arrows,automata,shapes,positioning,shadows,trees}
\usetikzlibrary{shapes,snakes,shadows}
\usetikzlibrary{shapes.arrows}
\usetikzlibrary{calc,shapes, positioning}
\usetikzlibrary{decorations.text}
\usetikzlibrary{matrix,chains,positioning,decorations.pathreplacing,arrows}
\usetikzlibrary{bayesnet}
\usetikzlibrary{shadows.blur}
\usetikzlibrary{shapes.geometric}

\usepackage{pgfplots}
\usepackage{pgfplotstable}
\usepackage{pgfmath,pgffor}
\usepgfplotslibrary{colorbrewer}
\pgfplotsset{compat = 1.14, cycle list/Set1-8}
\usetikzlibrary{pgfplots.statistics, pgfplots.colorbrewer}
\pgfplotsset{compat=1.8}

\tikzstyle{edge}=[-latex',draw=black!90,shorten <=1pt,shorten >=1pt]
\tikzstyle{redge}=[latex'-,draw=black!90,shorten <=1pt,shorten >=1pt]
\tikzstyle{dedge}=[latex'-latex',draw=black!90,shorten <=1pt,shorten >=1pt]

\tikzstyle{block}=[draw, text width=5em,align=center,shape=rectangle, rounded corners, , align=center]
\tikzstyle{nobox}=[align=center]
\definecolor{emb}{RGB}{209,228,252}
\definecolor{hidden-blue}{RGB}{194,232,247}
\definecolor{hidden-orange}{RGB}{224,224,224}
\definecolor{hidden-yellow}{RGB}{242,244,193}
\definecolor{output-purple}{RGB}{219,203,231}
\definecolor{output-green}{RGB}{204,231,207}
\definecolor{hiddendraw}{RGB}{10,128,122}
\definecolor{myred2}{HTML}{F875AA}
\definecolor{mypurple2}{HTML}{D2E0FB}

\definecolor{myred}{HTML}{F8F6F4}
\definecolor{mypurple}{HTML}{FFDFDF}
\definecolor{myyellow}{HTML}{FFF6F6}
\definecolor{mygreen}{HTML}{D2E0FB}
\usepackage{todonotes}
 \usepackage{svg}

\DeclareRobustCommand{\corrmail}{\text{\scalebox{0.8}{\faEnvelope[regular]}}}
\usepackage{todonotes}

\usepackage{fontawesome5}
\providecommand{\faEnvelopeO}{\faEnvelopeOpen}

\title{ABRAgent: An Autonomous Battery Research Agent for Evidence-Grounded Design and Physics-Guided Evaluation} 

\author[1]{Yingying Wu}
\author[1]{Kaiquan Hu}
\author[1]{Bingyu Cao}
\author[1]{Zishan Zhao}
\author[1,\corrmail]{Changyi Ma}
\author[1]{Xuan Song}
\contribution[\corrmail]{Corresponding Author \\[3pt]
\normalfont\footnotesize \texttt{yywu25@mails.jlu.edu.cn, hukq25@mails.jlu.edu.cn, caoby26@mails.jlu.edu.cn, zhaozs26@mails.jlu.edu.cn, changyima@jlu.edu.cn, songxuan@jlu.edu.cn}}
\affiliation[1]{ School of Artificial Intelligence, Jilin University}
\abstract{%
  {\setlength{\parskip}{3pt}\small
  Battery design depends on combining material properties, electrode and electrolyte selections, and cell-level constraints that are rarely reported under the same testing conditions. Here we introduce the \textbf{A}utonomous \textbf{B}attery \textbf{R}esearch \textbf{Agent} (\textbf{ABRAgent}), a workflow that extracts structured literature records, retrieves relevant evidence, drafts and audits cell-level proposals, and pairs each design rationale with the experiments still needed to test it. We demonstrate the knowledge-preparation pipeline on an archive of 242 bibliographic entries. In a high-energy lithium-metal design task, independent review caught evidence imported from mismatched chemistries and removed an unsupported specific-energy claim, while keeping the proposed cell configuration and its unresolved cycling question intact. For discharge evaluation, a dual-electrode single-particle-model physics-informed neural network (SPM-PINN) runs on a registered graphite-silicon/NMC811 parameterization. Across three particle radii at 1C, the surrogate agrees with a finite-volume reference to within 32.9 to 88.7 mV in root-mean-square voltage and 1.85 to 6.11\% in converted cell specific energy. Finally, five archived tasks, including a cobalt-free Li-rich cathode study, show how material hypotheses are structured into controlled experimental plans. Together, these results show how traceable proposals and independent review can support battery design while keeping the boundaries of physical models, literature evidence, and planned tests explicit.

  }%
  \par\vspace{4pt}
  \begin{minipage}{\linewidth}
    \centering
    \includegraphics[width=1\linewidth, height=0.4\textheight, keepaspectratio]{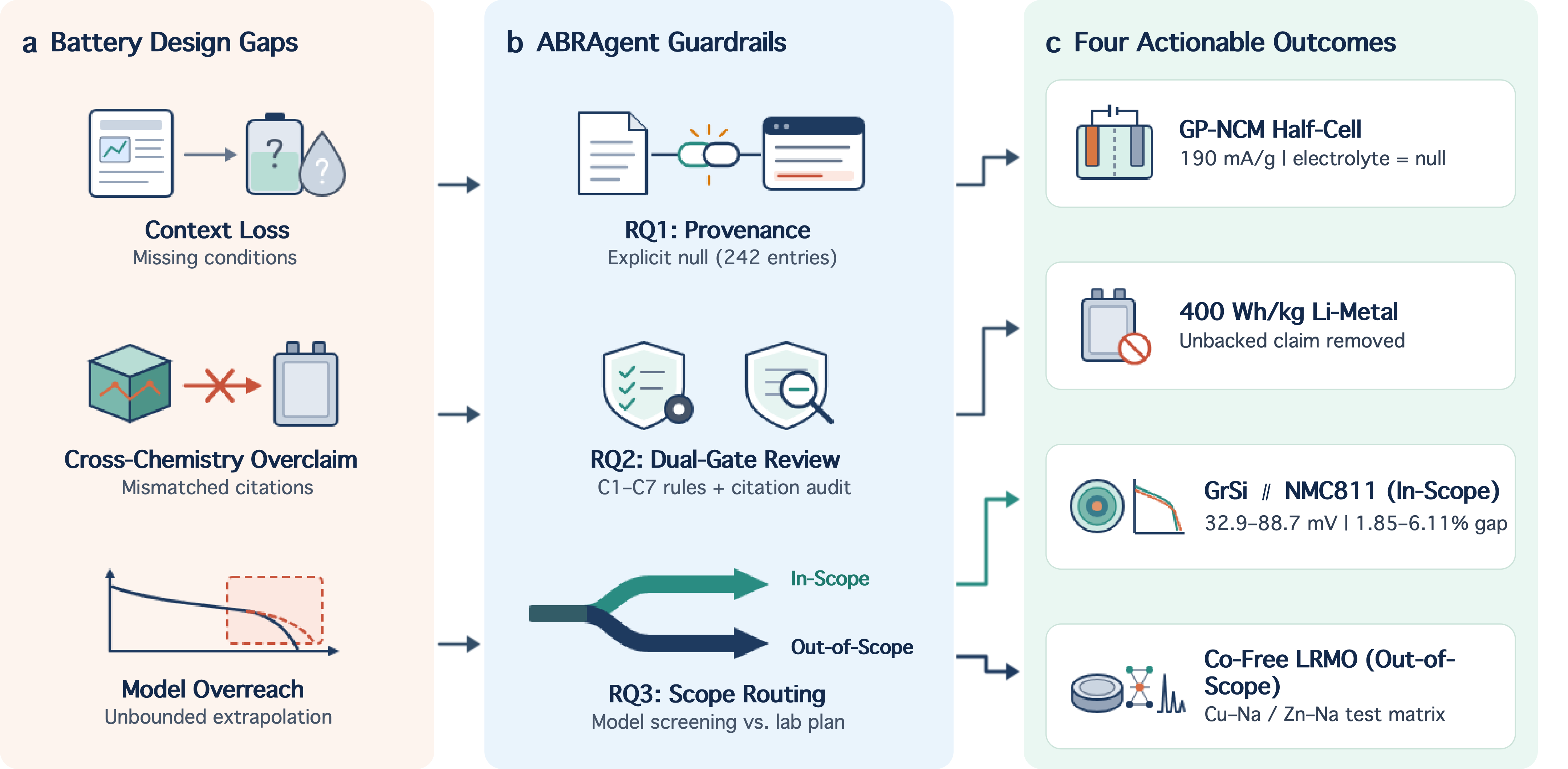}
    \captionsetup{font=footnotesize, skip=2pt}
    \captionof*{figure}{\textbf{Overview of ABRAgent.} \textbf{a}, Core evidence and modeling gaps in battery design. \textbf{b}, Guardrails for provenance tracking, dual-gate review, and scope-bounded routing (RQ1 to RQ3). \textbf{c}, Traceable outputs across the four evaluated cases.}
  \end{minipage}%
}

\begin{document}
\enlargethispage{1.4cm}
\vspace*{-0.8cm}
\maketitle

\begin{tikzpicture}[remember picture, overlay]
  \node[anchor=north, yshift=-0.42cm, inner sep=0pt] at (current page.north) {%
    \makebox[\textwidth][s]{%
      \raisebox{-0.5\height}{\includegraphics[height=1.25cm]{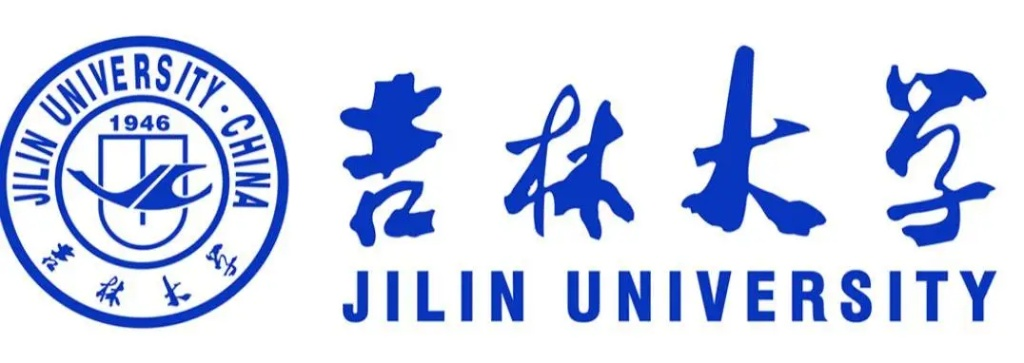}}%
      \hfill
      \raisebox{-0.5\height}{%
        \includegraphics[height=1.25cm]{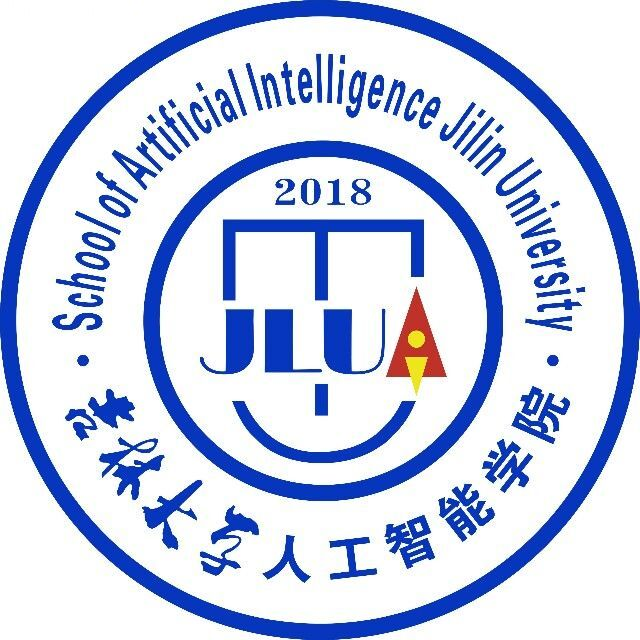}%
        \hspace{0.2cm}%
        \includegraphics[height=1.25cm]{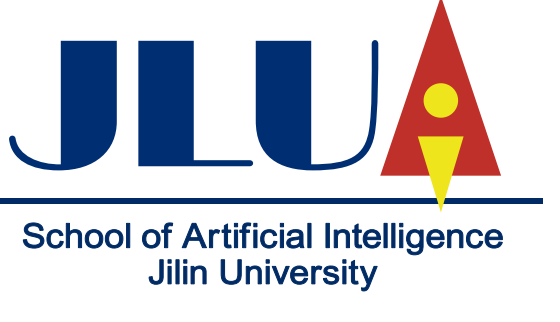}%
      }%
      \hfill
      \raisebox{-0.5\height}{\includegraphics[height=1.25cm]{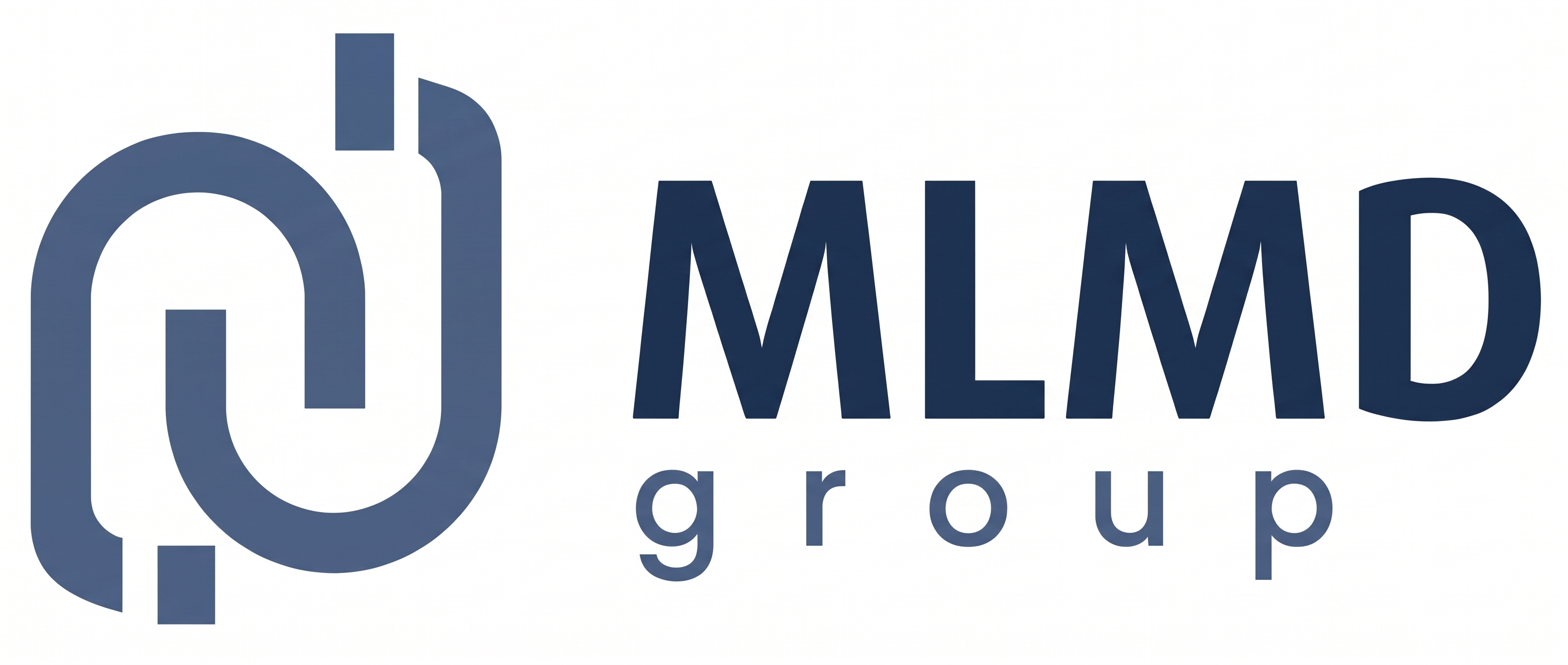}}%
    }%
  };
\end{tikzpicture}

\newpage
\tableofcontents
\newpage
  
%\contribution[\dag]{Corresponding Authors} 
%\contribution[\ddag]{Project Leader} 
 
%\correspondence{\email{yywu25@mails.jlu.edu.cn, hukq25@mails.jlu.edu.cn, caoby26@mails.jlu.edu.cn,zhaozs26@mails.jlu.edu.cn, changyima@jlu.edu.cn, songxuan@jlu.edu.cn}}

\section{Introduction}
\subsection{Battery design couples materials, cell architecture, and operation}
Developing rechargeable batteries involves trade-offs across multiple scales. A material with high theoretical capacity can still deliver less usable energy at practical loadings if its voltage profile, transport kinetics, interphase, or counter-electrode pairing limits utilization. Electrode design adds choices over thickness, porosity, and particle size, while cell engineering brings in electrolyte volume, current collectors, separators, packaging, and excess capacity on the counter electrode. Battery research has long treated energy, power, cycle life, and manufacturability as coupled objectives \cite{r24,r25}. Work on phosphate cathodes and carbon anodes shows how host structure shapes electrode behavior \cite{r43,r0}, while electrolyte and interphase chemistry can determine whether a given electrode pair remains stable across the target voltage window \cite{r50}.

Because of this coupling, battery data only make sense in context. Cathode capacity per gram of active oxide cannot be compared directly with cell-level specific energy per kilogram of assembled cell. A nominal 5C rate also depends on the capacity used to define 1C. A thin electrode paired with excess lithium metal can probe intrinsic material behavior in the lab, whereas a high-loading, lean-electrolyte full cell introduces much stricter limits. A single positive result therefore supports a narrow next step, such as shortlisting a candidate for testing, rather than a broad performance claim. Earlier work on cycle-life prediction and history-dependent behavior in lithium-ion cells has already shown how strongly apparent performance depends on the test protocol \cite{r44,r59}.

High-energy lithium-metal pouch cells offer a clear example. Careful interfacial and solvation design has enabled cell-level specific energies near or above 500 Wh/kg under specific cell builds and protocols \cite{o3,o14}. These studies help guide candidate search by spelling out the exact conditions behind each result. They also provide a realistic baseline for judging the gap between a paper proposal and a working cell. Any research assistant drawing on such frontier results needs to keep those conditions attached, especially when the target chemistry, electrolyte amount, or cycling goal differs from the cited work.

\subsection{Research questions and contributions}
Existing tools rarely connect literature extraction, claim verification, and physical modeling within a single traceable workflow. General language models can summarize papers or suggest candidate formulations, yet they often blend measurements from incompatible test setups or apply simplified physics models beyond their valid parameter ranges. To address this gap, we introduce \textbf{ABRAgent} (\textbf{A}utonomous \textbf{B}attery \textbf{R}esearch \textbf{Agent}), that is, a research workflow that links structured literature records to audited cell-level proposals, bounded surrogate simulations, and controlled experimental plans. This study examines how ABRAgent preserves experimental context, revises unsupported claims, and matches downstream decisions to model scope. Each research question pairs a workflow capability with its corresponding evaluation.

\paragraph{RQ1. How can ABRAgent reconstruct a reported battery test with its source and measurement conditions?\\} 
\textbf{Insight 1.} Reliable reuse of literature data depends as much on flagging what is missing as on extracting what is reported. In the GP-NCM record, keeping the counter electrode, rate definition, voltage window, and temperature while marking the omitted electrolyte as unspecified prevents hidden assumptions in later design steps (methods in Section~\ref{sec:mknowledge}, results in Section~\ref{sec:knowledge}).

\paragraph{RQ2. How does independent review revise a screened proposal when evidence comes from a different chemistry?\\}

\textbf{Insight 2.} Provenance-grounded review catches unsupported cross-chemistry extrapolations without throwing away an otherwise viable candidate. In the archived lithium-metal task, tracing citations back to mismatched chemistries led to removing an unsupported specific-energy estimate while keeping the proposed configuration and its open cycling question (methods in Sections~\ref{sec:mretrieval} and~\ref{sec:morchestration}, results in Section~\ref{sec:design}).

\paragraph{RQ3. How does model applicability shape the next research decision?\\}

\textbf{Insight 3.} Clear model-scope boundaries determine whether a candidate goes to numerical screening or directly to experimental planning. Within the registered graphite-silicon/NMC811 parameterization, finite-volume comparisons quantify the error bounds relevant to geometry screening. Outside that scope, as in the Li-rich cathode case, ABRAgent instead organizes literature-grounded controls and measurements for researcher-specified candidates (methods in Sections~\ref{sec:mpinn} and~\ref{sec:mexperiment}, results in Sections~\ref{sec:physics} and~\ref{sec:case}). 
\section{Related Work}
\subsection{Materials data and scientific evidence}
Scientific literature, supporting information, and computational databases offer complementary forms of evidence: journal articles explain why measurements were performed, supplementary figures supply procedural details required to interpret them, and structural databases provide standardized identifiers alongside computed properties. Platforms such as the Materials Project, pymatgen, and Materials Cloud have established infrastructure for organizing and exchanging computational materials data \cite{o2,r71,r30}. Meanwhile, literature extraction and domain-specific embeddings have improved access to chemical entities and textual relationships \cite{r73,r3}, and machine-learning models for materials discovery can screen candidates at scale \cite{r72}.

Despite these advances, computational screening and literature extraction are rarely integrated with explicit provenance tracking at the cell-design level. A database query establishes material identity and calculated structure, whereas literature records supply measured electrochemical performance tied to specific testing conditions; combining both in one proposal requires keeping their origins distinguishable and stating how far each conclusion transfers. ABRAgent addresses this gap by retaining the verbatim source passage alongside each structured record, allowing reviewers to trace every parameter and verify its measurement context before reuse.

\subsection{Hybrid retrieval and scientific claim verification}
Retrieval-augmented generation brings external passages into a language model's context \cite{o5}. Dense retrieval and sentence embeddings capture semantic similarity, whereas lexical methods such as BM25 recover exact formulas and terminology \cite{r8,r10,r75}. Rank fusion combines these ranked lists without requiring retrieval scores across channels to be calibrated on the same scale \cite{o1}, while multi-task benchmarks, late interaction, zero-shot retrieval, and retrieval during generation further characterize where retrieval quality varies \cite{r12,r40,r42,r13}.

In battery design, however, recovering a topically relevant passage does not guarantee that it supports the specific number, mechanism, or design choice for which it is cited. Scientific claim verification, citation-aware generation, and atomic factuality evaluation provide frameworks for checking support at the level of individual assertions \cite{r11,r63,r15,r14}. Because hybrid retrieval and claim verification target distinct failure modes—evidence coverage versus inferential validity—treating them separately is essential: a proposal may cite a valid lithium-metal study while overstating what its test conditions imply for a high-nickel pouch cell. ABRAgent therefore pairs hybrid retrieval with an independent, claim-level review stage.

\subsection{Scientific agents and research workflows}
Agentic frameworks use intermediate observations to guide subsequent actions: ReAct interleaves reasoning with tool calls, Toolformer explores learned tool invocation, and Reflexion incorporates feedback into later attempts \cite{o13,r17,r18}, while AutoGen supports role-based collaboration and Tree of Thoughts explores alternatives via structured search \cite{r19,r20}. In the physical sciences, autonomous workflows have also coupled computation, experimental planning, and robotic execution within specialized laboratory domains \cite{r22,r23,r21,r34,r49}.

ABRAgent targets an earlier, routine decision point in battery research that precedes closed-loop robotic execution. Rather than automating synthesis end to end, it produces inspectable cell-level proposals and experimental plans for researcher review, invoking a registered physical model only when the target chemistry and available inputs lie within model scope. Its primary unit of evaluation is therefore the traceable link connecting a scientific claim, a design decision, and the evidence required to act on it.

\subsection{Reduced battery models and physics-informed surrogates}
Single-particle models idealize each porous electrode as a representative spherical particle and provide a practical basis for discharge screening, while extensions that resolve electrolyte dynamics address a wider range of transport phenomena \cite{o12,r4,r27}. Physics-informed neural networks approximate these solutions by embedding differential equations and boundary conditions into the training objective; their numerical accuracy depends on the parameter regime, training procedure, and weighting of residual terms \cite{o11,r29,r47}.

Unlike standalone surrogate studies that focus solely on solver accuracy, ABRAgent embeds the surrogate within an evidence-grounded design workflow where model applicability is explicitly bounded. The surrogate is tied to a registered chemistry and operates strictly on declared inputs: finite-volume comparisons quantify numerical agreement within that scope, whereas candidates outside the registered parameterization are routed to structured experimental planning rather than unvalidated extrapolation.
\section{Methods}
\subsection{Research workflow and stage checks}\label{sec:workflow}
\begin{figure}[!htb]
  \centering
  \includegraphics[width=\textwidth]{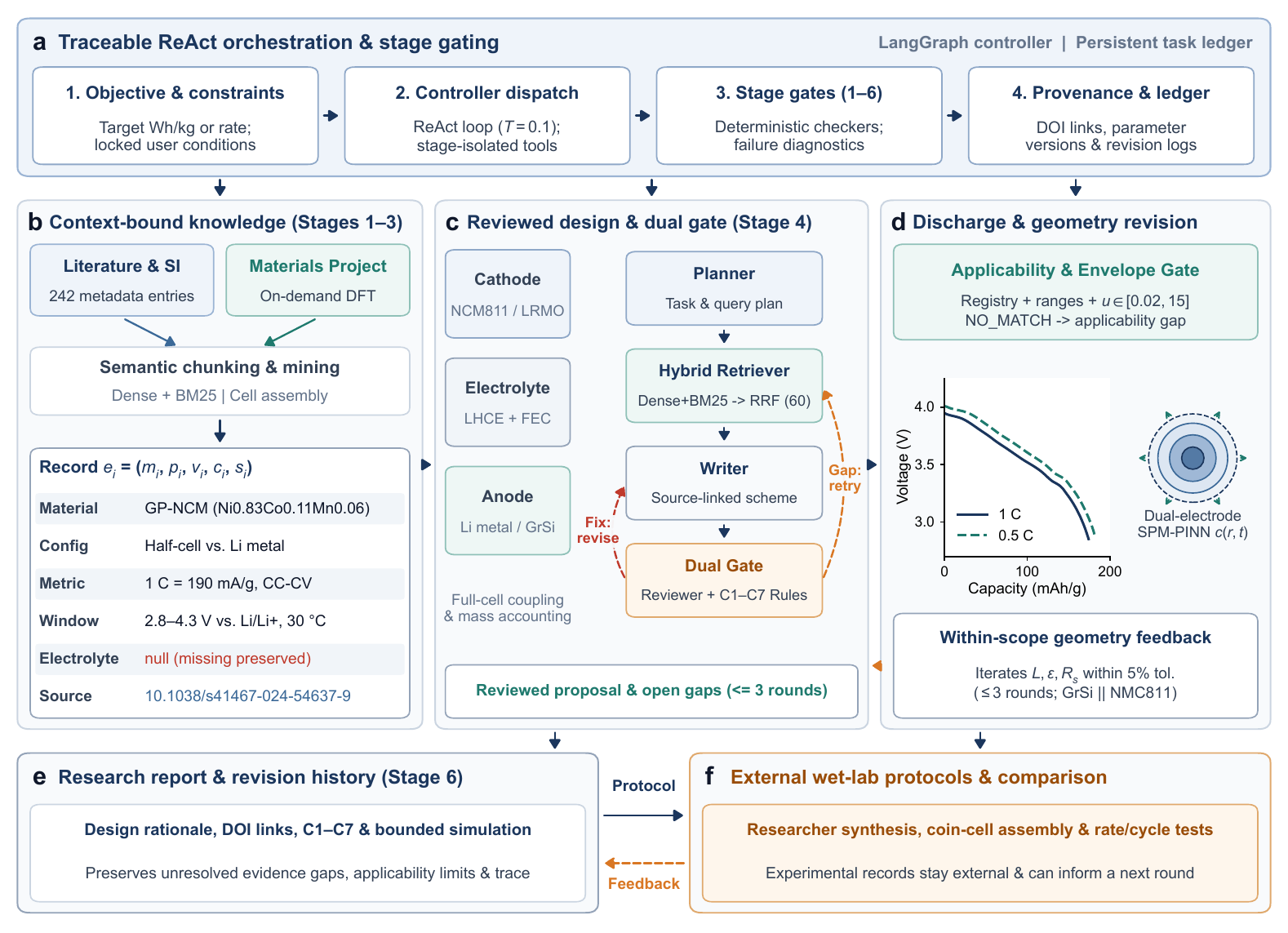}
 \caption{\textbf{ABRAgent research workflow and feedback paths.} \textbf{a}, Tool orchestration, stage checks, and task ledger tracking across all stages. \textbf{b}, Literature parsing, indexing, and structured extraction (Stages 1 to 3), with optional Materials Project queries. \textbf{c}, The Planner, Retriever, Writer, and Reviewer draft and revise candidate designs with \texttt{RelationEngine} screening (rules \texttt{C1--C7}, Stage 4). \textbf{d}, Registered battery systems undergo SPM-PINN discharge evaluation and geometry revision (Stage 5). \textbf{e}, ABRAgent compiles a research report, experimental protocols, monitoring trace, and revision history (Stage 6). \textbf{f}, External laboratory synthesis, electrochemical testing, and report comparison execute the Stage 6 protocols, returning new experimental observations for later design rounds.}
  \label{fig:framework}
\end{figure}

ABRAgent runs through six stages across panels b to e of Figure~\ref{fig:framework}, coordinated by the orchestration and gating layer in panel a and linked to external laboratory testing in panel f. Specifically, panel b covers (1) literature parsing and classification, (2) paragraph-level semantic indexing, and (3) structured extraction; panel c handles (4) candidate generation and independent review; panel d performs (5) physics-based discharge evaluation and geometry revision for compatible candidates; and panel e covers (6) report compilation, revision history, and experimental planning, whose protocols feed into external laboratory synthesis, testing, and report comparison in panel f for subsequent design rounds. A LangGraph ReAct controller selects the next tool based on incoming results \cite{o13}. At each step, stage checks confirm that required files exist and meet the acceptance rules. When a check fails, it logs the failure reason so the controller can fix the issue.

% \textcolor{blue}{???
% ABRAgent runs through six stages across panels \textbf{b} to \textbf{f} of Figure~\ref{fig:framework}, coordinated by the orchestration and gating layer in panel \textbf{a}. Specifically, panel \textbf{b} covers (1) literature parsing and classification, (2) paragraph-level semantic indexing, and (3) structured extraction. Panel \textbf{c} handles (4) candidate generation and independent review, and panel \textbf{d} performs (5) physics-based discharge evaluation for compatible candidates. Panels \textbf{e} and \textbf{f} cover (6) report compilation and experimental planning, separating the saved research report from external laboratory synthesis and testing. A LangGraph ReAct controller selects the next tool based on incoming results \cite{o13}. At each step, stage checks confirm that required files exist and meet the acceptance rules. When a check fails, it logs the failure reason so the controller can fix the issue.
% } 

% \textcolor{blue}{
% Fig 1? caption{\textbf{ABRAgent research workflow and feedback paths.} \textbf{a}, Tool orchestration, stage checks, and task ledger tracking across all stages. \textbf{b}, Literature parsing, indexing, and structured extraction (Stages 1 to 3), with optional Materials Project queries. \textbf{c}, The Planner, Retriever, Writer, and Reviewer draft and revise candidate designs with \texttt{RelationEngine} screening (rules \texttt{C1} to \texttt{C7}, Stage 4). \textbf{d}, Registered battery systems undergo SPM-PINN discharge evaluation and geometry updates (Stage 5). \textbf{e}, ABRAgent compiles a research report, monitoring trace, and revision history (Stage 6). \textbf{f}, External laboratory synthesis and electrochemical testing execute the Stage 6 protocols, returning new experimental observations for later design rounds.}
% }

Each run starts from a target objective and user-specified constraints, which remain locked to the proposal through evidence collection, design, and testing. If a claim lacks evidence, the controller returns to retrieval. If a parameter changes, it sends the proposal back to review. Because the task record saves all intermediate outputs, proposal versions, check results, and review notes, any decision can be traced back to the exact evidence and parameter values available at the time.

Information passes across stages in distinct forms. Knowledge preparation outputs source passages and structured records, while the design stage produces the cell configuration and its rationale. When applicable, the physics step takes only the subset of parameters supported by the model, and the final report records computed values together with their mass basis and scope checks. Experimental protocols and researcher-supplied lab data can then enter subsequent rounds. Tracking these handoffs matters because a mistake introduced at one boundary can carry through even when the final proposal reads smoothly.
\subsection{RQ1: Knowledge preparation and structured extraction}\label{sec:mknowledge}
The knowledge base comprises battery journal articles and their supplementary materials. After regex-based DOI extraction across leading and trailing PDF pages, the MinerU API (\texttt{v4}, \texttt{vlm} mode with formula and table recognition enabled) converts PDF documents into Markdown, merging each main article with its supplement while storing bibliographic metadata and routing documents into battery-system and component directories (\texttt{cathode}, \texttt{anode}, and \texttt{electrolyte}). Bilingual rule-based cleaning removes boilerplate noise and assigns each passage ($\ge 50$ characters) one of six mutually exclusive semantic labels (electrochemical performance, material properties and characterization, material preparation, mechanism/simulation, overview, and filtered non-body text). For vector indexing, long passages retain both a full-paragraph entry and sentence-aligned sub-segments (default window $7{,}500$ characters with $750$-character overlap, re-indexable at $2{,}000$ characters with $200$-character overlap), keyed by deterministic SHA-1 \texttt{para-} identifiers; for structured data mining, cleaned text is segmented at sentence boundaries into chunks of up to $2{,}000$ tokens (triggered above $3{,}000$ tokens) alongside parsed HTML table rows.

Material extraction executes a multi-phase pipeline (\texttt{deepseek-chat} / \texttt{deepseek-v4-flash}, temperature $0.1$, $1{,}024$ max output tokens per extraction call) targeting compositions, modifications, intrinsic physical properties, electrochemical metrics, synthesis routes, and measurement conditions using a structured schema (Supplementary~\ref{sec:supp_system}). Three-layer normalization (\texttt{MaterialNormalizer} and \texttt{LabelNormalizer}) separates host stoichiometry, material aliases, and surface coating or doping tags against \texttt{candidates.json} and \texttt{alias\_map.json} while preserving verbatim source text. Numerical values are paired with reported units, and \texttt{cell\_assembler} links working electrodes, counter electrodes, electrolytes, and test protocols under deterministic SHA-256 \texttt{CELL\_} identifiers while keeping intrinsic crystal or transport properties attached to material nodes. Unreported conditions are recorded explicitly as \texttt{null} rather than filled with an assumed baseline, preserving both document DOIs and passage identifiers downstream.

The sample counts reported in the Results correspond to the archived assembly task, where both document-level and record-level counts are logged because a single article often reports multiple variants and a single figure can underpin several records.

\subsection{RQ2: Task planning and hybrid retrieval}\label{sec:mretrieval}
The Planner identifies the target property, operating conditions, allowable design choices, and user-locked specifications, generating subqueries for component selection, mechanisms, compatibility, parameterization, and evidence gaps, while \texttt{RelationEngine.query\_modifiers} injects chemistry-aware boost and exclusion terms prior to search. Each query remains linked to the subquestion it addresses so downstream review can distinguish topical matches from decision-grade evidence.

Dense vectors ($4{,}096$ dimensions) are generated via Ollama using \texttt{qwen3-embedding:8b} and stored in ChromaDB (\texttt{v1.5.9}, collection \texttt{battery\_\allowbreak paragraphs\_q}). In parallel, lexical search runs through \texttt{rank-bm25} (\texttt{v0.2.2}, \texttt{BM25Okapi} with $k_1=1.5$, $b=0.75$, and $\epsilon=0.25$) using a bilingual, formula-preserving regex tokenizer aligned by passage identifier. Each query retrieves at least $30$ to $50$ candidates per channel, applies component and semantic-label filters with a $20\%$ diversity penalty beyond two passages per paper, and keeps the top $K=50$ fused passages per task ($25$ active passages capped at $60{,}000$ characters for generation and review). Letting $r_j(d)$ denote the one-based rank of passage $d$ in ranked list $j$, the reciprocal rank fusion score is
\begin{equation}
S(d)=\sum_{j:\,d\in L_j}\frac{1}{60+r_j(d)}.
\end{equation}
Passages are deduplicated by identifier while retaining source wording and DOI metadata for the Writer and Reviewer. Optional Materials Project MCP queries (\texttt{mp-api} \texttt{v0.46.5}) attach \texttt{mp-} identifiers and tag DFT structural entries so they cannot substitute for electrochemical cycling evidence \cite{o2}. When the Reviewer flags an evidence gap, targeted supplementary retrieval (up to $2$ rounds of $3$ queries, top-$k=25$ per round) extends the task's evidence pool without altering the status of earlier source claims.

\subsection{RQ2: Versioned design, checks, and revision}\label{sec:morchestration}
The controller coordinates design through a LangGraph ReAct reasoning--action--observation loop (recursion limit $25$) powered by \texttt{deepseek-v4-flash} (OpenAI-compatible API, temperature $0.1$, default maximum output $8{,}192$--$16{,}384$ tokens with a $32{,}768$-token truncation-retry ceiling; \texttt{MiniMax-M2.7-highspeed} also supported), while \texttt{StageManager} and deterministic checkers gate stage transitions. Before narrative generation, a structured geometry block freezes declared electrode thicknesses, porosities, particle radii, and provenance tags so prose edits cannot silently overwrite numerical inputs. Within Stage~4, the Writer compiles a five-section proposal bound to a persistent ledger (\texttt{scheme\_ledger.json}) that tracks parameter values, units, measurement conditions, user-locked constraints, and SHA-256 version hashes.

Programmatic validation checks schema completeness, parameter declarations, units, locked fields, citations, and version hashes, verifies that declared components match registered candidates, parent phases, or parsed electrolyte families, and evaluates the \texttt{RelationEngine} \texttt{C1--C7} screening rules (Table~\ref{tab:rules}). Separately, the independent LLM Reviewer examines whether each scientific claim follows from its cited passage, checks cross-chemistry applicability and mass-budget arithmetic, and returns exact verbatim quotes and parameter paths for defective statements. Rather than regenerating full text, a trusted patch merger (\texttt{design\_repair}) issues block- and field-scoped write permits verified against base SHA-256 hashes, leaving unflagged text and user-locked parameters byte-identical. Execution terminates upon review approval or budget exhaustion (up to $N=3$ scientific content-repair rounds, $3$ independent format-repair attempts, and up to $6$ review passes), archiving the final proposal, revision audit trail, unresolved gaps, and termination status.

In the 400 Wh/kg case, the archive preserves three distinct artifacts: the initial proposal specifying the formulation and quantitative expectations, the deterministic assessment logging triggered rules, and the Reviewer log tracing objections to specific citations. Separating these artifacts distinguishes structured-output errors from scientific review findings.

\subsection{RQ3: SPM-PINN formulation and reference evaluation}\label{sec:mpinn}
Two electrode-specific neural networks ($2$ hidden layers,  $30$ units per layer, ELU activation; full training hyperparameters in Supplementary Note~\ref{sec:supp_pinn}) approximate radial solid-state diffusion. For electrode $j$, using normalized stoichiometry $x_j=c_{s,j}/c_{s,\max,j}$, dimensionless radius $\rho=r/R_{s,j}$, and dimensionless time $\tau=tD_{s,j}/R_{s,j}^{2}$, the governing equation is
\begin{equation}
\frac{\partial x_j}{\partial\tau}=\frac{1}{\rho^2}
\frac{\partial}{\partial\rho}\left(\rho^2\frac{\partial x_j}{\partial\rho}\right),
\qquad x_j(\rho,0)=x_{0,j}.
\end{equation}
The surface flux is set by the applied current and electrode geometry, and the inner boundary enforces radial symmetry at the numerical cutoff. Each network predicts deviations from the initial state, trained with an objective combining PDE, initial-condition, surface-flux, and symmetry residuals. At inference, predicted surface stoichiometries feed into electrode open-circuit potential functions and Butler--Volmer overpotential expressions (complete boundary and kinetic equations in Supplementary Note~\ref{sec:supp_pinn}), yielding the cell voltage as the difference between positive and negative electrode potentials plus their signed kinetic contributions.

The current evaluation uses the registered GrSi/NMC811 parameterization at 298.15 K (Supplementary Table~\ref{tab:registered_parameters}), benchmarked against an independent finite-volume solver with 400 control volumes per electrode. This comparison treats the finite-volume solution as a numerical reference for the governing equations under matched parameters and cutoff conditions to isolate discrepancies arising from the surrogate and discretization. Metrics are separated into common-time voltage accuracy, state evolution, and independent cutoff-based quantities, with specific energy computed using the cathode active-mass normalization and conversion described in Section~\ref{sec:revision}. Each numerical record logs the parameter vector passed to both solvers, initial stoichiometries, current convention, output time grid, voltage-cutoff rule, and model checkpoint alongside the finite-volume settings. The dual-electrode SPM-PINN workflow is illustrated in Fig.~\ref{fig:spm_pinn_workflow}.

\subsection{RQ3: Experimental planning and report generation}\label{sec:mexperiment}
The experimental planning module starts from the current proposal, its fixed constraints, and the retrieved evidence, organizing materials synthesis, electrode fabrication, cell assembly, controls, measurement endpoints, and evaluation criteria. Proposed choices retain links to their supporting rationale, while parameters requiring further study remain tied to preliminary experiments or selection criteria. A consistency check verifies material identities, units, and test constraints against the proposal, and local revisions update the plan without altering the proposal version or the underlying experimental questions.

In the LRMO case, the plan distinguishes design suggestions from downstream laboratory samples and separates material hypotheses from experimental endpoints. A structured sample map is defined to record each composition, processing route, mass loading, cell configuration, and test date, alongside a comparison log that tracks which proposal fields match laboratory execution and which change. To support repeatability assessment, the plan specifies both independent replicate cells and dispersion metrics rather than relying on repeated cycles of a single cell, ensuring that performance comparisons are interpreted relative to shared controls and testing conditions.

Report generation consolidates material-selection rationales, candidate comparisons, current parameters, review outcomes, and auxiliary model results when available, reading versioned values from the design ledger and rendering the experimental plan from its saved record. Source citations and open limitations are preserved in the final output, together with the identifiers, sources, conditions, and documented deviations required for downstream comparison.

\subsection{Evaluation design and evidence sources}
We assess ABRAgent across four tasks, each targeting a distinct part of the workflow.

First, we check an extracted half-cell record against its source passage for material identity, cell configuration, rate definition, voltage window, and temperature. Second, we examine an archived design revision by comparing the initial proposal, rule-screening log, reviewer comments, and final revised text. Third, we benchmark the surrogate against a finite-volume reference under the same parameterization and voltage cutoff, measuring both common-time voltage errors and cutoff-based capacity and energy gaps. Fourth, we review an archived cathode formulation case to verify its control groups and see whether the planned measurements directly test each hypothesis.

The extraction and design cases are descriptive audits of archived runs that test traceability and revision behavior. By contrast, the numerical benchmark runs are conducted under controlled simulation settings, while the cathode case documents researcher-selected candidates and planned laboratory tests. Each finding is interpreted strictly within its source context and evaluation setup.
\section{Results}
\subsection{RQ1: Context-preserving reconstruction of battery evidence}
\label{sec:knowledge}
ABRAgent represents each observation as a source-linked record
\begin{equation}
e_i=(m_i,p_i,v_i,c_i,s_i),
\end{equation}
where $m_i$ denotes the normalized material or cell, $p_i$ the property, $v_i$ the value and unit, $c_i$ the measurement conditions, and $s_i$ the supporting passage and bibliographic identifier. Measurement conditions capture electrode configuration, voltage window, rate definition, temperature, and electrolyte whenever reported. Original terminology remains accessible for inspection, and missing values are left explicitly null so that context inferred from a related passage or a default baseline is never attributed to the cited source.

The corpus metadata snapshot contains 242 entries spanning cathode, anode, and electrolyte categories. In the archived assembly task, 10 of 86 available extraction files were sampled, yielding 76 material entries and 124 cell records. These counts reflect the granularity of the recorded task: a single article often generates multiple material or cell records when it reports several formulations, controls, and testing protocols. Establishing corpus coverage and extraction accuracy therefore requires reference annotations at both the document and record levels.

\begin{figure}[!htb]
  \centering
  \includegraphics[width=\textwidth]{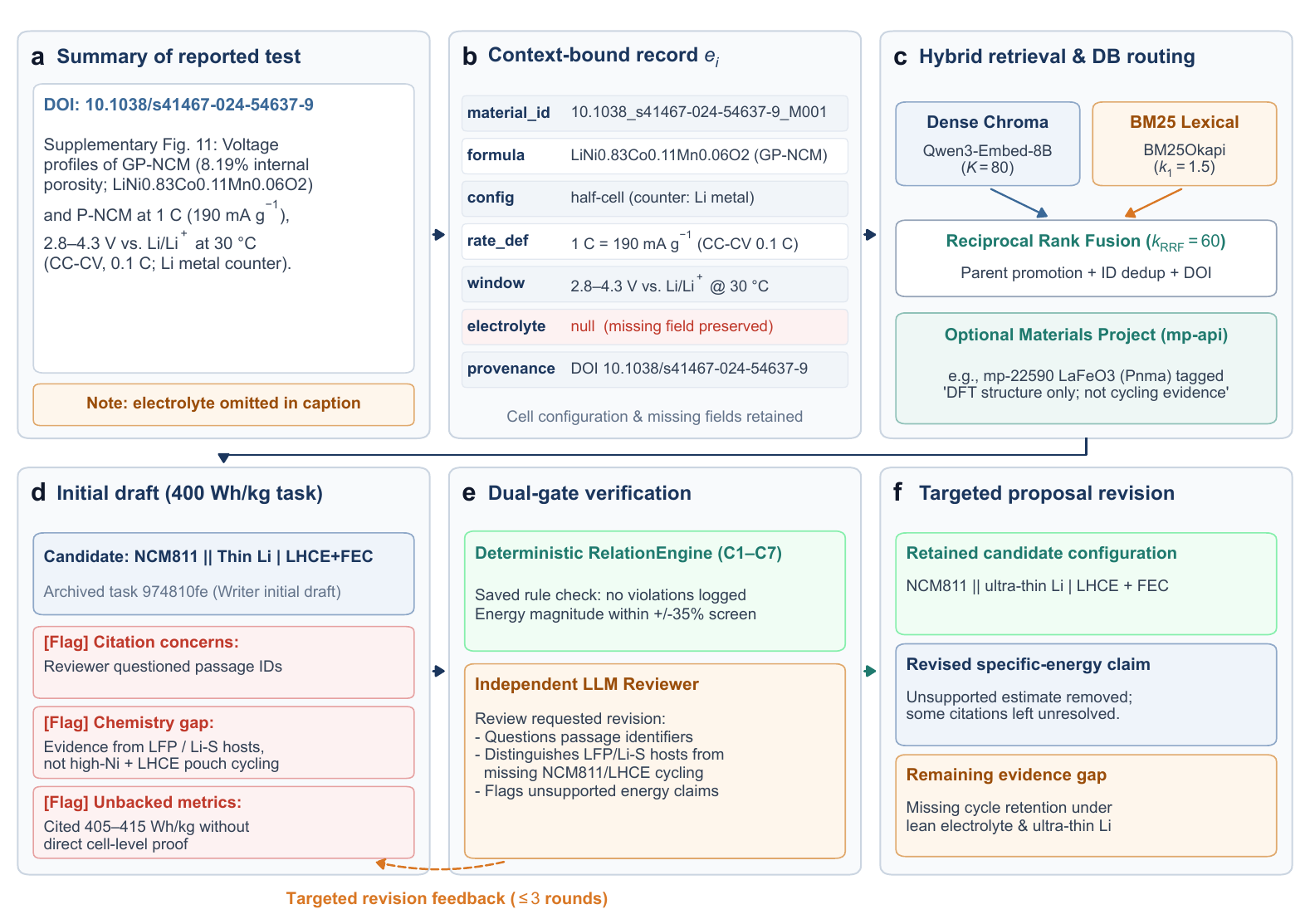}
  \caption{\textbf{Evidence reconstruction and revision of an archived proposal.} \textbf{a--b}, Summary of a GP-NCM half-cell test \cite{o6} and its corresponding structured record. \textbf{c}, Dense and lexical retrieval combined via reciprocal rank fusion; optional Materials Project lookup is illustrated with the $\mathrm{LaFeO_3}$ structure \texttt{mp-22590}. \textbf{d--f}, In a 400 Wh/kg Li-metal design task, review questioned citation support, cross-chemistry relevance, and projected performance; revision removed the unsupported specific-energy claim while retaining the cycling evidence gap.}
  \label{fig:evidence_review}
\end{figure}

The GP-NCM example in Figure~\ref{fig:evidence_review} illustrates why preserving these fields matters. Drawn from Supplementary Figure 11 of the gradient-porous Ni-rich cathode study \cite{o6}, the extracted record captures the lithium counter electrode, a 1C rate definition of 190 mA/g, a 2.8--4.3 V window versus Li/Li$^+$, and a temperature of $30\,^{\circ}\mathrm{C}$. Because the passage omits the electrolyte, that field remains null. Although the same retrieval collection includes a separate Li$\parallel$Cu electrolyte reference from Lu et al. using 1 M LiPF$_6$ in EC/DEC (1:1 by volume) \cite{o9}, its presence does not justify importing that composition into the GP-NCM record, even if the candidate under discussion could plausibly use it.

Material records support queries about what was measured, whereas cell records attach the identities of paired components and the test configuration. Separating the two is essential when multiple papers share a material name but employ different electrode architectures: a query on high-rate cathode performance can recover a reported capacity while preserving the distinction between a lithium-metal half-cell and a target full cell, and a reviewer can see exactly which field is missing before requesting a narrower passage.

\subsection{RQ2: Candidate screening and proposal revision}\label{sec:design}
Stage 4 divides design across planning, retrieval, writing, and review. The Planner decomposes the objective into subquestions covering individual components and their interactions. The Retriever searches dense Chroma and lexical BM25 indexes, merging ranked lists via reciprocal rank fusion with $k_{\mathrm{RRF}}=60$ \cite{o1,o5}, and queries the Materials Project for calculated structural data with provenance identifiers when useful \cite{o2}. The Writer compiles candidate components, operating conditions, and supporting passages, while the Reviewer evaluates scientific reasoning and citation support. Separately, RelationEngine applies encoded compatibility and energy screening rules.

Table~\ref{tab:rules} summarizes the seven screening rules (\texttt{C1--C7}) implemented in \texttt{RelationEngine}, preceded by a fail-closed check that verifies whether declared electrodes and electrolytes match registered candidates, parent phases, or parsed solvent--salt families without inheriting electrochemical performance. Depending on the rule, triggered actions recommend interfacial mitigation (\texttt{C1}, \texttt{C3}, \texttt{C4}), check for a recognized mitigation or declared user-locked modification under ultra-high-voltage carbonate operation (\texttt{C2}), record an audit note on transition-metal dissolution (\texttt{C5}), screen graphite anodes and estimate cathode-level energy at $\ge 400$ Wh/kg (\texttt{C6}), or flag targets of $\ge 500$ Wh/kg as frontier objectives retained with explicit mass-budget and cycling caveats (\texttt{C7}). Published liquid and microemulsion Li-metal pouch cells exceeding $500$ Wh/kg motivate treating \texttt{C7} as a frontier flag rather than a hard rejection \cite{o3,o14}.

\begin{table}[!htb]
\centering
\caption{Implemented screening rules (\texttt{C1--C7}) in \texttt{RelationEngine}, listing each encoded trigger and its recorded action.}
\label{tab:rules}
\begin{tabularx}{\linewidth}{l p{0.37\linewidth} X}
\toprule
Rule & Encoded trigger & Recorded action\\
\midrule
C1 & Carbonate electrolyte and cathode cutoff $> 4.3$ V & Recommend cathode coating, single-crystal morphology, or fluorinated additives.\\
C2 & EC carbonate class and cathode cutoff $> 4.6$ V & Check recognized mitigation or declared user-locked modification.\\
C3 & Lithium-metal anode with carbonate electrolyte & Recommend artificial SEI or lithiophilic host and Coulombic-efficiency evaluation.\\
C4 & Silicon-based anode & Suggest FEC additive and review first-cycle efficiency and binder mechanics.\\
C5 & LNMO or Li-rich manganate cathode & Flag Mn dissolution, crossover, and separator/scavenger protection for review.\\
C6 & Target specific energy $\ge 400$ Wh/kg & Apply the encoded graphite screen and evaluate cathode active-material energy.\\
C7 & Target specific energy $\ge 500$ Wh/kg & Flag as a frontier research objective and retain for mass-budget and gap assessment.\\
\bottomrule
\end{tabularx}
\end{table}

The archived 400 Wh/kg lithium-metal task illustrates how these two checks operate independently on the same proposal. The candidate paired NMC811 (recorded as NCM811 in the library) with thin lithium and a localized high-concentration electrolyte containing fluoroethylene carbonate. Programmatic screening logged no violations and accepted the energy magnitude for screening, whereas the Reviewer flagged unresolved passage identifiers and questioned extrapolating cycling claims from LiFePO$_4$ and Li--S host studies to a high-nickel pouch cell. A configuration can thus pass encoded screening while still requiring direct evidence before specific-energy or cycling claims are warranted.

Revision preserved the cell configuration, removed an unsupported 405--415 Wh/kg estimate, and explicitly documented the lack of cycling evidence for thin lithium under lean-electrolyte conditions. Several citations remained unresolved after revision, which is an informative outcome that pinpoints where traceability broke down and where follow-up retrieval is needed. In a separate LaFeO$_3$ coating task, review caught that retrieved literature addressed anodes rather than cathode coatings; the returned Materials Project entry \texttt{mp-22590} confirmed the calculated orthorhombic structure, establishing material identity while leaving coating performance to experimental verification.

These examples highlight distinct targets of revision: a missing passage identifier can be repaired by tracing the underlying source; an unsupported claim under target conditions must be narrowed or removed; and a configuration failing a compatibility check requires either component substitution or documented mitigation. Logging what changed and why ensures that a proposal with an acknowledged gap remains actionable as a candidate for experimental planning.

\subsection{RQ3: Physics-guided evaluation and parameter revision}\label{sec:physics}
\subsubsection{Numerical comparison with a finite-volume reference}\label{sec:numerical}
Stage 5 invokes a pure-NumPy dual-electrode SPM-PINN for candidates covered by the registered GrSi/NMC811 parameterization at 298.15 K. The single-particle reduction idealizes each porous electrode as a representative active particle, whose diffusion and surface-flux assumptions bound what can be inferred from predicted curves \cite{o12,r4,r27}. PINNs approximate these solutions using PDE residuals alongside initial and boundary constraints \cite{o11,r29,r47}. Here, we benchmark the trained surrogate against a finite-volume discretization of the same governing equations using 400 radial control volumes per electrode.

Under the default geometry at 0.5C and a 2.8 V cutoff, the surrogate predicted a cathode specific capacity of 183.90 mAh/g and a mean discharge voltage of 3.612 V, corresponding to roughly 664.28 Wh/kg on a cathode-active-material basis and 279.00 Wh/kg on a converted cell basis ($\alpha_{\mathrm{cell}} = 0.42$). Recording the mass basis of every energy figure prevents apparent discrepancies caused by mixing bases even when underlying voltage trajectories agree.

The parameter sweep covers five relative radii (0.5, 0.7, 1.0, 1.5, and 2.0) across three rates (0.2C, 1C, and 3C; full 15-condition sweep in Supplementary Table~\ref{tab:full_spm_sweep}). Table~\ref{tab:voltage} summarizes the three representative 1C particle-radius comparisons. Trajectory errors are computed on a common time grid where negative surface stoichiometry is at least 0.02 and positive surface stoichiometry is at most 0.99, whereas capacity and specific energy are evaluated at the 2.8 V cutoff. Separating these two domains is necessary because common-time voltage accuracy and cutoff-based energy capture different aspects of numerical agreement.

Across all three radii, maximum absolute voltage error substantially exceeds the RMS error. The discharge curves place this divergence near the end of discharge, where a steep positive-electrode pseudo-open-circuit potential amplifies small surface-stoichiometry differences into larger voltage deviations. Terminal deviations also shift the cutoff time, introducing a capacity discrepancy that contributes to the energy gap independently of mid-discharge voltage accuracy. The positive specific-energy gaps in Table~\ref{tab:voltage} are specific to these three conditions and do not establish a uniform sign of bias across arbitrary geometries or rates.

\begin{table}[!htb]
\centering
\caption{Numerical comparison at \(1\,\mathrm{C}\). Paired entries report
PINN / finite-volume values. Converted cell specific energy uses
\(\alpha_{\mathrm{cell}}=0.42\).}
\label{tab:voltage}
\begin{tabular}{rrrrrrr}
\toprule
Rel. radius & RMS (mV) & Max (mV) & Points & Capacity (mAh/g) & Energy (Wh/kg) & Relative gap \\
\midrule
0.7 & 88.7 & 395.6 & 88 & 183.2/174.3 & 276.3/260.3 & +6.16\% \\
1.0 & 73.8 & 377.2 & 86 & 175.6/169.2 & 262.0/250.7 & +4.54\% \\
1.5 & 32.9 & 172.5 & 80 & 160.3/157.9 & 234.8/230.4 & +1.90\% \\
\bottomrule
\end{tabular}
\end{table}

\begin{figure}[!htb]
  \centering
  \includegraphics[width=\textwidth]{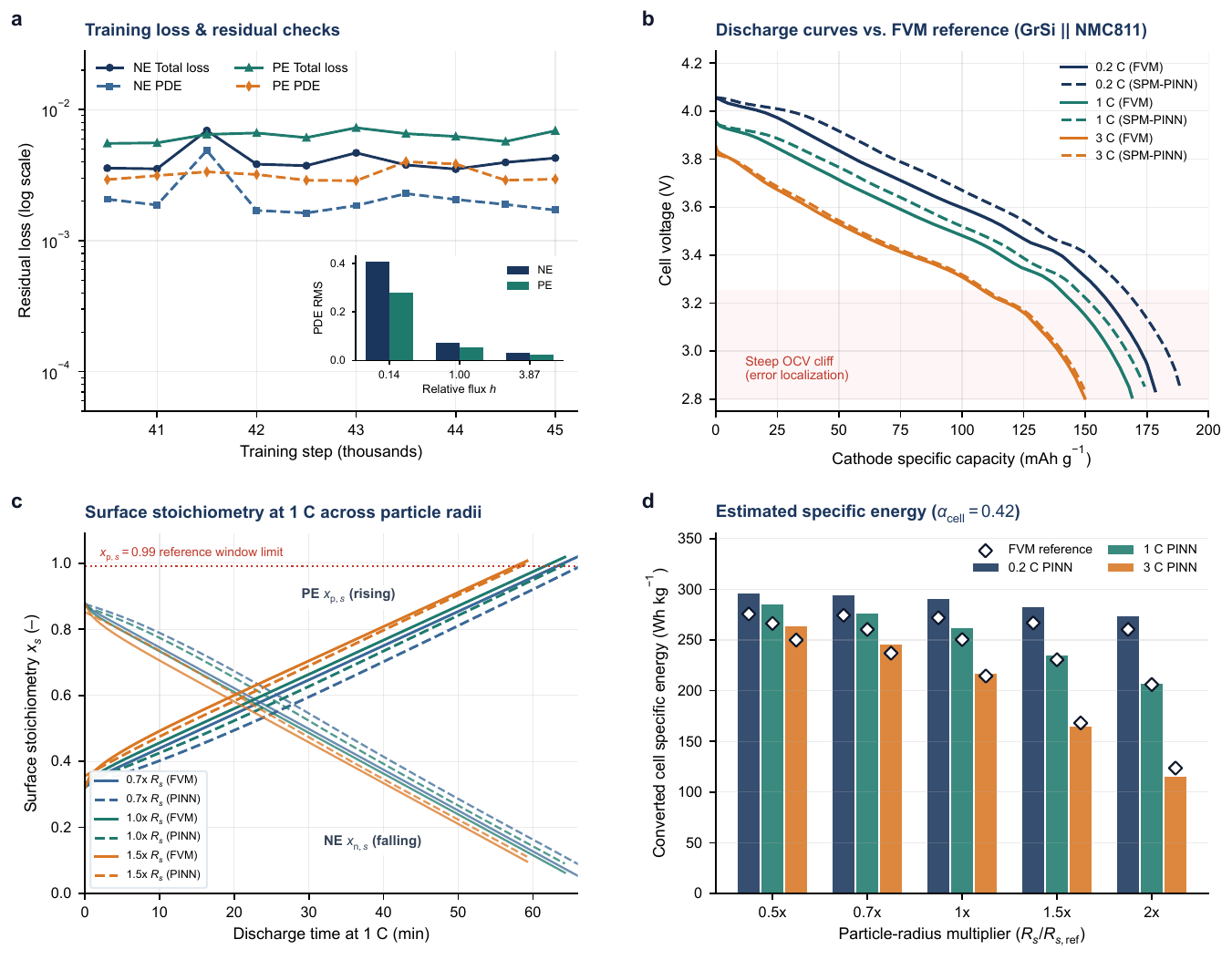}
  \caption{\textbf{Numerical assessment of the GrSi$\parallel$NMC811 surrogate.} \textbf{a}, Training loss over the final reported steps and PDE residuals at three relative fluxes. \textbf{b}, Discharge curves at 0.2C, 1C, and 3C from the finite-volume solver (solid) and SPM-PINN (dashed). \textbf{c}, Surface stoichiometry at 1C for three particle radii. \textbf{d}, Estimated cell specific energy across 15 radius and rate conditions ($\alpha_{\mathrm{cell}} = 0.42$), comparing SPM-PINN (bars) with the finite-volume reference (diamonds).}
  \label{fig:physics-results}
\end{figure}

Together, the two metrics serve complementary diagnostic roles: discharge-wide RMS error summarizes trajectory fidelity, while cutoff-based specific energy reflects the decision quantity used in screening. Any geometry showing favorable predicted energy alongside pronounced near-cutoff divergence should report both. Figure~\ref{fig:physics-results} presents the training diagnostics, discharge curves, surface-stoichiometry trajectories, and 15-condition sweep alongside the aggregate table.

\subsubsection{Parameter revision and mass accounting}\label{sec:revision}
\begin{figure}[!htbp]
  \centering
  \includegraphics[width=\textwidth]{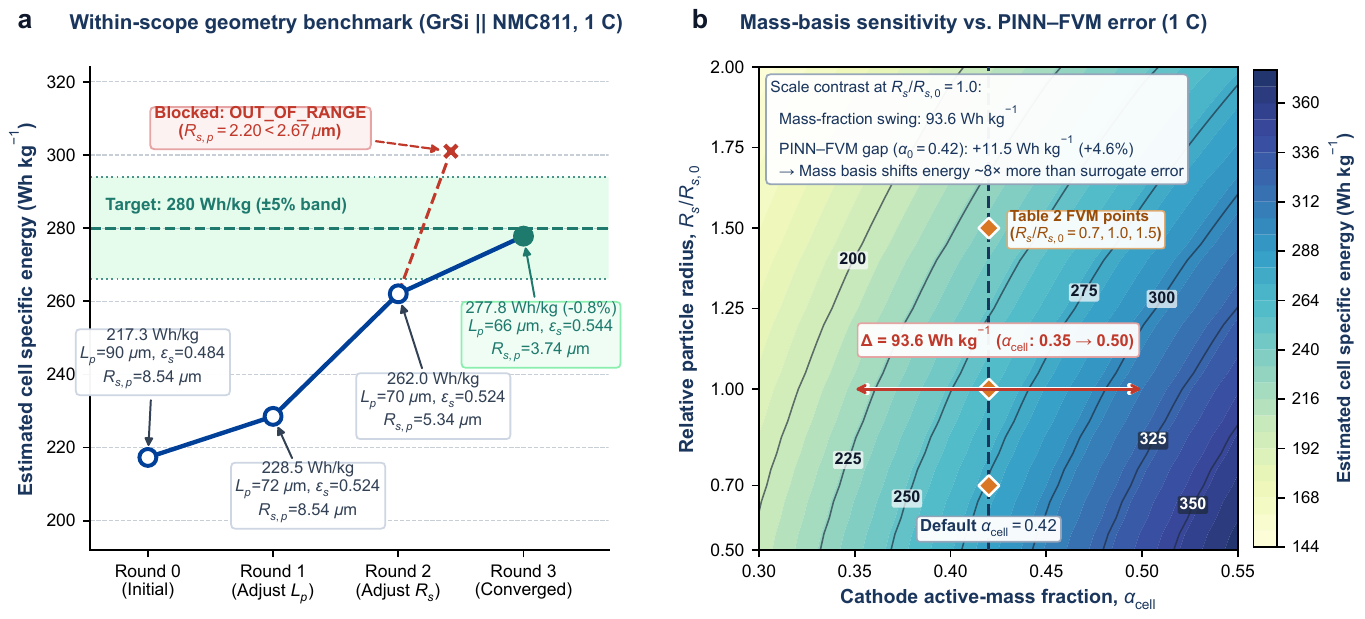}
  \caption{\textbf{Controlled within-scope geometry revision benchmark and mass-fraction sensitivity ($\mathrm{GrSi\parallel NMC811}$, 1C, 2.8 V cutoff).} \textbf{a}, Three-round parameter progression adjusting cathode thickness $L_p$, active solid fraction $\epsilon_{s,p}$, and particle radius $R_s$ toward a $280\,\mathrm{Wh/kg}\pm 5\%$ target ($\alpha_{\mathrm{cell}}=0.42$), showing pre-flight \texttt{OUT\_OF\_RANGE} interception below $R_{s,p}=2.67\,\mu\mathrm{m}$. \textbf{b}, Contour surface of $\widehat{E}_{\mathrm{cell}}$ across cathode active-mass fraction $\alpha_{\mathrm{cell}}$ and relative particle radius $R_s/R_{s,0}$ at 1C, contrasting the $93.6\,\mathrm{Wh/kg}$ mass-basis swing ($\alpha_{\mathrm{cell}}=0.35\to 0.50$) against the Table~\ref{tab:voltage} PINN--FVM benchmark points (diamonds at $\alpha_{\mathrm{cell}}=0.42$).}
  \label{fig:revision_sensitivity}
\end{figure}

For candidates within the registered parameterization, the controller can adjust electrode thickness, porosity, and particle radius and re-evaluate discharge behavior. The archived implementation permits up to three revision rounds with a $\pm5\%$ tolerance around the design target, retaining the highest valid estimate if no iteration falls within tolerance. Reproducing this selection requires logging all tested parameter vectors, fixed settings, and the termination reason. To illustrate this loop inside the valid model regime (separately from the five out-of-scope archived tasks evaluated below), Figure~\ref{fig:revision_sensitivity}a traces a controlled 1C GrSi$\parallel$NMC811 benchmark targeting $280\,\mathrm{Wh/kg}\pm 5\%$ at $\alpha_{\mathrm{cell}}=0.42$: sequential adjustments to $L_p$, $\epsilon_{s,p}$, and $R_s$ raise the estimate from $217.3$ to $228.5$, $262.0$, and $277.8\,\mathrm{Wh/kg}$ ($-0.8\%$), while a trial probing $R_{s,p}=2.20\,\mu\mathrm{m}$ below the registered $2.67\,\mu\mathrm{m}$ floor is intercepted pre-flight as \texttt{OUT\_OF\_RANGE}.

Runtime energy estimation uses the constant-current expression
\begin{equation}
\widehat E_{\rm cell}=\alpha_{\rm cell}
 \frac{I t_{\rm cut}\overline{V}}{3600m_{\rm active,p}},
\qquad m_{\rm active,p}=A L_p\epsilon_{s,p}\rho_p ,
\end{equation}
where $I$ is in amperes, $t_{\rm cut}$ in seconds, and $m_{\rm active,p}$ in kilograms, using $\rho_p=4900\,\mathrm{kg\,m^{-3}}$, a 2.8 V cutoff, and $\alpha_{\rm cell}=0.42$. Mean voltage $\overline{V}$ is computed over valid samples up to cutoff, with a time-weighted integral serving as the exact counterpart for unevenly spaced grids.

Because $\alpha_{\mathrm{cell}}$ represents a fixed active-cathode mass fraction, geometry comparisons at constant $\alpha_{\mathrm{cell}}$ reflect changes in discharge energy per unit cathode active mass on a common scale. In practice, however, cell mass fractions shift with electrode thickness, N/P balancing, and electrolyte inventory. Any claim relying on lean electrolyte or ultra-thin lithium therefore requires explicit mass accounting across active materials, current collectors, separator, electrolyte, tabs, and packaging under a declared cell format. Nominal gains computed at fixed $\alpha_{\mathrm{cell}}$ must be reassessed whenever geometry alters the inactive mass burden.

Mapping $\widehat{E}_{\mathrm{cell}}$ across $\alpha_{\mathrm{cell}}\in[0.30,0.55]$ and $R_s/R_{s,0}\in[0.5,2.0]$ at 1C (Figure~\ref{fig:revision_sensitivity}b) shows that varying $\alpha_{\mathrm{cell}}$ from $0.35$ to $0.50$ at the nominal particle radius shifts predicted cell specific energy by $93.6\,\mathrm{Wh/kg}$ (from $218.4$ to $312.0\,\mathrm{Wh/kg}$), roughly eight times the $+11.5\,\mathrm{Wh/kg}$ ($+4.62\%$) PINN--FVM discrepancy at $\alpha_{\mathrm{cell}}=0.42$, demonstrating that cell-level mass accounting dominates over surrogate approximation error.

\FloatBarrier

\subsection{RQ3: Archived design tasks and Li-rich cathode case}\label{sec:case}
Five archived tasks illustrate distinct research questions (summarized in Supplementary Table~\ref{tab:supp_cases}). Three targeted liquid lithium-metal cells at 420, 450, and 500 Wh/kg, where unresolved issues centered on full-cell mass budgets and cycling stability under simultaneous constraints. Although lithium-metal protection literature documents interphase and architecture effects under specific conditions \cite{o4,o8}, those studies guide mechanism and measurement selection rather than resolving the behavior of all three proposed pouch-cell configurations.

The remaining two tasks focused on high-rate operation and doping of cobalt-free Li-rich manganese-based oxide (LRMO). The first specified a K/F co-doped Li$_{1.18}$K$_{0.02}$Ni$_{0.2}$Mn$_{0.6}$O$_{1.98}$F$_{0.02}$ cathode paired with a lithium counter electrode and 1 M LiPF$_6$ in EC/DMC (1:1 by volume), targeting at least 140 mAh/g at 5C. The archive identified three plausible rate bottlenecks (cathode transport, lithium-metal interfacial polarization, and electrolyte stability), each implying a different diagnostic test, since improving cathode transport alone may still leave performance limited by interfacial polarization or high-voltage electrolyte degradation.

In the second LRMO task, researchers specified Cu--Na and Zn--Na co-doping candidates, and ABRAgent structured a comparison anchored to published single-site Na doping. Peng et al. reported $c$-axis lattice expansion upon Na incorporation \cite{o10}, while Liu et al. reported an initial discharge capacity of 204 mAh/g at 0.1C and 87.4\% retention after 100 cycles for a Na-doped sample \cite{o7}. These findings motivate including a Na-only control and tracking structural descriptors, though their numerical metrics remain tied to their respective compositions and protocols and cannot be imported as performance expectations for Cu--Na or Zn--Na co-doping.

The resulting plan pairs the two co-doped series with undoped, K/F, and Na-only controls: the undoped baseline establishes reference behavior, the K/F route links back to the prior formulation, and the Na-only control isolates the effect of Na from any added Cu or Zn contribution. A shared 2.0--4.8 V window and 0.1--5C rate protocol define a common test envelope. If 1C retention above 74\% is adopted as a decision criterion, both the cycle count and denominator cycle must be fixed in advance alongside matched mass loadings, formation and rest protocols, rate definitions, and capacity mass bases.

\begin{figure}[!htbp]
  \centering
  \includegraphics[width=\textwidth]{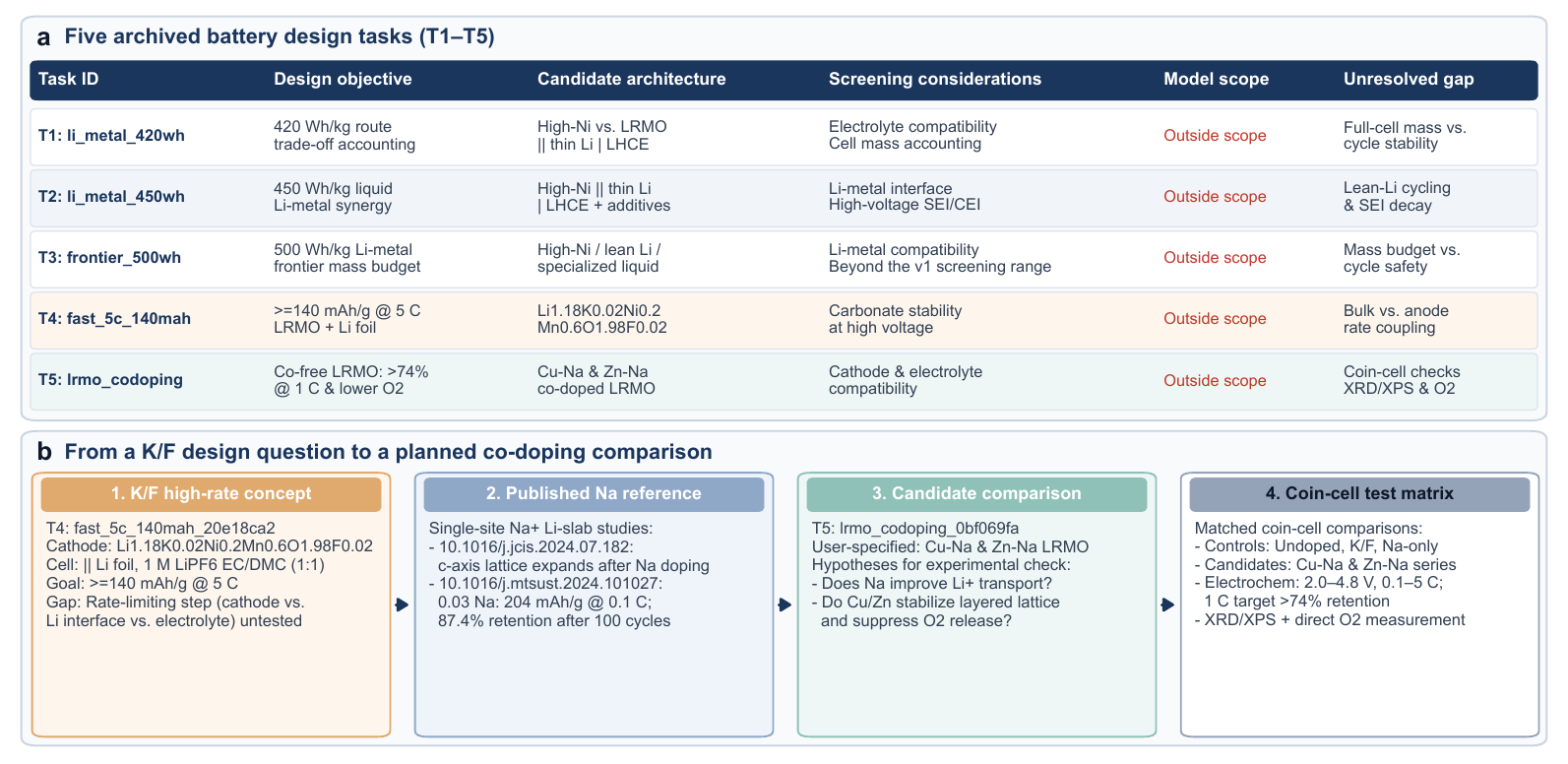}
  \caption{\textbf{Archived design tasks and proposed tests for a Li-rich cathode.} \textbf{a}, Five tasks summarizing target properties, candidate configurations, screening considerations, model scope, and unresolved questions. \textbf{b}, Researcher-specified K/F design and subsequent comparison of Cu--Na and Zn--Na candidates anchored to published single-site Na results \cite{o10,o7}, followed by the planned coin-cell comparisons.}
  \label{fig:comparison}
\end{figure}

\begin{figure}[!htbp]
    \centering
    \includegraphics[width=\linewidth]{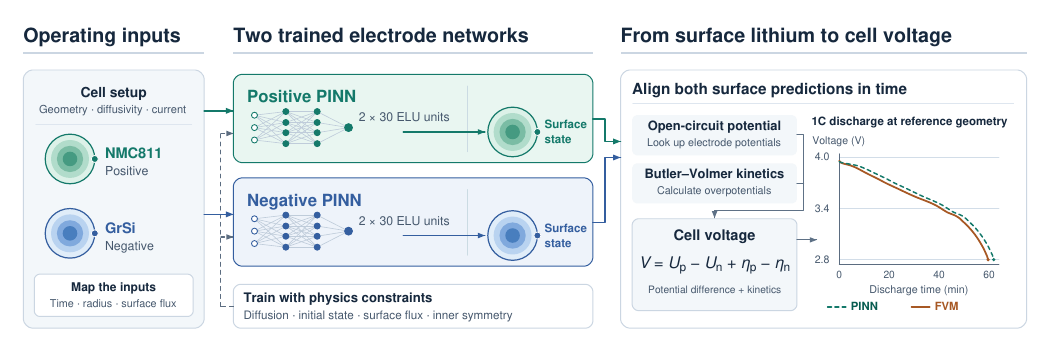}
    \caption{Dual-electrode SPM-PINN workflow. The electrode networks predict surface stoichiometries, which are converted to cell voltage using open-circuit potentials and Butler--Volmer kinetics. The predicted \(1\,\mathrm{C}\) discharge curve is compared with the finite-volume reference.}
    \label{fig:spm_pinn_workflow}
\end{figure}

X-ray diffraction and X-ray photoelectron spectroscopy address structural and surface changes, whereas claims regarding oxygen release require gas-evolution measurements or another directly justified oxygen-sensitive probe; rate-capacity changes alone leave competing mechanisms unresolved. Because all five archived tasks lie outside the registered GrSi/NMC811 model, their primary output is a structured specification of evidence, controls, and measurements. Figure~\ref{fig:comparison} summarizes the five tasks and the LRMO comparison plan.

The team has also drafted formulation protocols and compared them against laboratory reports. Here, we present this case strictly as documented formulation planning and report comparison rather than a quantitative experimental validation. Establishing a quantitative comparison in future work requires mapping each fabricated sample to a dated proposal version and its corresponding control, while preserving actual composition, testing protocol, replicate count, rate-by-rate values, and dispersion. Such mapping is essential whenever published references, doping illustrations, and internal laboratory records are discussed together, because evidence timing determines whether a comparison reflects retrospective reconstruction or prospective validation.

\subsection{Synthesis across the four evaluations}
Taken together, the four evaluations test distinct aspects of research assistance: the GP-NCM case examines whether measurement context is preserved; the 400 Wh/kg task tests whether independent review can challenge a proposal that has already passed rule screening; the GrSi/NMC811 benchmark quantifies numerical approximation within a fixed parameterization; and the cobalt-free LRMO archive shows how researcher-specified candidates are organized into a controlled test plan with mechanism-linked measurements.

The design revision underscores why completeness and correctness must be evaluated separately. A proposal can populate every field and pass rule checks while still relying on literature from a mismatched chemistry; conversely, a sound experimental plan often begins with explicit evidence gaps that it is designed to resolve. Systems rewarded solely for completeness risk producing answers that appear more definitive than the evidence supports. Practical utility therefore depends on keeping unresolved fields visible and identifying an actionable next experiment.

Equally important is attributing the origin of each hypothesis. In the LRMO archive, Cu--Na and Zn--Na selection is attributed to the researchers, while ABRAgent is credited with benchmarking those candidates against published evidence and structuring the test plan. Making this division explicit clarifies the workflow's contribution and provides a clear boundary between automated evidence synthesis and researcher-led design decisions.
\section{Discussion}
\subsection{Evidence provenance and design review}
Battery design rationales frequently combine results from studies that employ different electrode configurations, electrolytes, and testing protocols. The GP-NCM example demonstrates why provenance must capture measurement conditions alongside the bibliographic citation: recording the lithium counter electrode and rate definition fixes the context of the reported performance, while leaving the unreported electrolyte field null preserves a concrete uncertainty for downstream review. Together, these fields allow a researcher to judge which observations can inform a proposed design and which require further verification.

The archived lithium-metal task illustrates the complementary roles of programmatic screening and independent review. Although the candidate passed encoded screening checks, the Reviewer flagged evidence drawn from mismatched chemistries and questioned the projected specific energy. Revision removed that estimate while retaining the unresolved cycling question under thin-lithium, lean-electrolyte conditions, and left several unresolved citation links visible. Keeping the initial proposal, review findings, and revised claims in a single versioned record makes both the correction and the remaining evidence gaps transparent prior to cell fabrication.

\subsection{Scope of the numerical and experimental evidence}
The SPM-PINN benchmark evaluates numerical agreement against a finite-volume reference for the registered graphite--silicon/NMC811 parameterization. Local voltage discrepancies near the discharge cutoff can shift predicted capacity and energy, and the converted cell specific energy depends directly on the assumed cathode active-mass fraction. Geometry comparisons should therefore share a common cutoff and mass basis, with predicted differences interpreted against the reference error bounds. Because the current model omits electrolyte transport, particle-size distributions, aging, and lithium plating, questions governed by those mechanisms require appropriate model extensions, chemistry-specific parameterization, and experimental validation \cite{r4,r27}.

The Li-rich cathode case highlights ABRAgent's role in experimental planning. Starting from researcher-specified Cu--Na and Zn--Na co-doping candidates, the workflow organized literature benchmarks, control groups, and diagnostic measurements, separating rate-performance questions from structural evolution and oxygen release. Establishing the performance of either formulation requires linking each experimental record to its proposal version, actual controls, matched testing conditions, and replicate measurements, while logging when experimental observations entered the workflow to distinguish retrospective reconstruction from prospective validation.

\subsection{Limitations and next evaluations}
The archived cases demonstrate how the workflow handles specific records and design decisions, whereas broader validation depends on corpus coverage, extraction and citation accuracy, access to empirical records, and the level of researcher intervention required. An independently annotated dataset would enable separate estimates of extraction accuracy and claim-level evidence support \cite{r11,r15,r63}. Controlled comparisons under matched retrieval and execution budgets (including ablations with and without independent review or targeted revision) would quantify the contribution of each module. Finally, prospective formulation studies should lock proposal versions, controls, and endpoints before laboratory testing begins and track researcher edits alongside sample-level outcomes.

\section{Conclusion}
ABRAgent supports battery material selection and cell-level proposal design by linking literature evidence and measurement conditions to design decisions, independent review, and experimental plans. In the archived lithium-metal task, review prompted removal of an unsupported specific-energy estimate while preserving the unresolved cycling question. For the registered graphite--silicon/NMC811 system, the surrogate achieved root-mean-square voltage differences of 32.9--88.7 mV and converted cell specific-energy differences of 1.85--6.11\% relative to the finite-volume reference across the three 1C particle-radius cases. Separately, the Li-rich cathode case showed how researcher-specified co-doping candidates can be structured into a controlled comparative test plan with explicit endpoints. Together, these results provide a traceable framework for reviewing battery design proposals and planning the measurements needed to test them.

\section*{Contributions}
Yingying Wu and Kaiquan Hu jointly designed and built the agent workflow and large language model integration in ABRAgent. Their work covered literature parsing, structured extraction, task planning, hybrid retrieval, evidence synthesis, and the pipeline for generating, reviewing, revising, and planning experiments for battery design proposals. 

Bingyu Cao led the design and implementation of the physics-informed neural network component, including the dual-electrode single-particle model, network training, discharge-response prediction, finite-volume benchmarking, and parameter sensitivity analysis. Zishan Zhao contributed to model verification, numerical testing, and result analysis.

Yingying Wu, Kaiquan Hu, Bingyu Cao, and Zishan Zhao drafted the manuscript, prepared the figures and supplementary materials, and verified the archived task records. Changyi Ma and Xuan Song conceived and led the project, guided the overall research direction, and revised the manuscript. All authors participated in technical discussions, reviewed the results, and approved the final version.

\section*{Acknowledgments}
This work grew out of active discussions and mutual support within the \href{https://cym-mc.github.io/mlmd.github.io/}{MLMD group}. We thank other group members for candid feedback, helpful discussions, and support throughout this study.

\clearpage
% clearpage
% \bibliographystyle{IEEEtran}
\bibliographystyle{abbrvnat}

\bibliography{reference}
\clearpage
\section{Supplementary Information}

\subsection{System configuration, extraction schema, and retrieval settings}\label{sec:supp_system}
This section documents the software stack, model configurations, and structured extraction schema used in ABRAgent.

\paragraph{LLM and agent orchestration.}
All planning, writing, experimental planning, and independent review steps in the archived workflow were executed using \texttt{deepseek-v4-flash} via the OpenAI-compatible DeepSeek API (with configurable support for \texttt{MiniMax-M2.7-highspeed} and \texttt{deepseek-chat} in extraction) at decoding temperature $T = 0.1$. Maximum output length (\texttt{max\_tokens}) was set to $8{,}192$ tokens in standalone multi-agent RAG and $16{,}384$ tokens in the integrated workflow (with a single truncation-retry ceiling \texttt{output\_max\_tokens} $= 32{,}768$ tokens; chunk-level extraction calls used $1{,}024$ tokens). The LangGraph ReAct controller (\texttt{langgraph} \texttt{v1.2.11}, \texttt{recursion\_limit} $= 25$) enforced a Stage~4 repair budget of up to $N = 3$ scientific content-revision rounds (plus up to $3$ deterministic format-repair attempts and $6$ total review passes) and up to $3$ Stage~5 geometry-revision rounds.

\paragraph{Document parsing and hybrid retrieval.}
PDF articles and supplementary files were parsed using the MinerU API (\texttt{v4}, \texttt{model\_version="vlm"} with formula and table recognition enabled). For dense indexing, cleaned non-boilerplate passages ($\ge 50$ characters) were dual-stored as full paragraphs and sentence-aligned sub-segments (default window $7{,}500$ characters with $750$-character overlap, re-indexable at $2{,}000$ characters with $200$-character overlap), whereas Stage~3 structured extraction segmented text at sentence boundaries into $2{,}000$-token chunks (triggered above $3{,}000$ tokens). Dense embeddings were generated with \texttt{qwen3-embedding:8b} ($4{,}096$ dimensions via Ollama) and indexed in ChromaDB (\texttt{chromadb} \texttt{v1.5.9}, \texttt{langchain-chroma} \texttt{v1.1.0}; $190{,}795$ segments in \texttt{battery\_paragraphs\_q}), paired with lexical BM25 retrieval implemented with \texttt{rank-bm25} (\texttt{v0.2.2}, \texttt{BM25Okapi} with $k_1 = 1.5$, $b = 0.75$, and $\epsilon = 0.25$) using a custom bilingual regex tokenizer that preserves chemical formulas, numeric-unit tokens, and CJK characters across up to $10{,}000$ Chroma-aligned passages. Each channel retrieved at least $30$--$50$ candidates per subquery, retaining the top $K = 50$ fused passages per task via reciprocal rank fusion ($k_{\mathrm{RRF}}=60$) and \texttt{passage\_id} deduplication ($25$ passages / $60{,}000$ characters active context).

\paragraph{Structured extraction schema.}
Each extracted observation $e_i=(m_i,p_i,v_i,c_i,s_i)$ conforms to the JSON schema summarized below, where unreported fields are stored explicitly as \texttt{null}:
\begin{itemize}
  \item \textbf{Material/Cell ($m_i$)}: normalized name, original source wording, chemical formula, modification/doping tags, and optional Materials Project ID.
  \item \textbf{Property and Value ($p_i, v_i$)}: property category, reported numerical value, reported unit, and verified converted value/unit.
  \item \textbf{Conditions ($c_i$)}: cell configuration (half-cell/full-cell), counter electrode, electrolyte composition, voltage window, C-rate definition, mass loading, and temperature.
  \item \textbf{Provenance ($s_i$)}: document identifier, section/figure reference, and verbatim passage ID.
\end{itemize}
Representative extracted JSON record for the GP-NCM half-cell observation shown in Figure~\ref{fig:evidence_review}a--b (DOI \nolinkurl{10.1038/s41467-024-54637-9}, Supplementary Fig.~11), illustrating explicit \texttt{null} preservation when electrolyte composition is omitted in the source caption:
\begin{lstlisting}[numbers=none]
{
  "paper_id": "10.1038/s41467-024-54637-9",
  "material": {
    "material_id": "10.1038_s41467-024-54637-9_M001",
    "short_name": "GP-NCM",
    "formula": "LiNi0.83Co0.11Mn0.06O2",
    "role": "novel",
    "modifications": ["gradient porous (8.19% internal porosity)", "K2SO4 molten-salt template"],
    "mp_id": null
  },
  "property_record": {
    "condition_id": "C009",
    "property_type": "electrochemical_performance",
    "property_name": "Capacity_Retention_Ratio",
    "value": { "value": 95.12, "unit": "%", "cycle_number": 100 }
  },
  "condition": {
    "battery_configuration": "half-cell",
    "reference_electrode": "Li metal",
    "electrolyte": null,
    "voltage_range": { "min": 2.8, "max": 4.3, "unit": "V", "reference": "Li/Li+" },
    "c_rate_or_current": { "value": 1, "unit": "C", "rate_definition": "1 C = 190 mA g^-1" },
    "mass_loading": { "value": 14.0, "unit": "mg cm^-2" },
    "temperature": { "value": 30.0, "unit": "degC" },
    "test_method": "CC-CV cycling test (CV cutoff 0.1 C)"
  },
  "provenance": {
    "doi": "10.1038/s41467-024-54637-9",
    "section_ref": "Supplementary Figure 11",
    "source_text": "Voltage profiles of GP-NCM and P-NCM during 1 C (1 C = 190 mA g^-1) cycling test between 2.8 V and 4.3 V at 30 degC, which were measured in half cells using Li metal as the counter electrodes."
  }
}
\end{lstlisting}

\subsection{Complete SPM-PINN equations and training hyperparameters}\label{sec:supp_pinn}
\paragraph{Model implementation.}
Separate networks predict the negative- and positive-electrode stoichiometry changes from normalized discharge progress, radial position, and surface flux. Each network contains an input batch-normalization layer, two fully connected hidden layers with 30 units and ELU activation, and one linear output unit. The governing equation is given in the main text; the initial condition, surface-flux boundary, and inner zero-gradient boundary are evaluated using the material parameters and numerical cutoffs listed in Table~\ref{tab:registered_parameters}.

Positive current denotes discharge. The surface stoichiometries are converted to voltage using the tabulated electrode OCP data \cite{chen2020development}, piecewise-linear interpolation with endpoint extrapolation, and symmetric Butler--Volmer kinetics:
\begin{equation}
 V=U_p(x_{p,s})-U_n(x_{n,s})+\eta_p-\eta_n.
\end{equation}
The OCP sources, temperature, kinetic parameters, and other system-specific values are listed in Table~\ref{tab:registered_parameters}.

\paragraph{Training configuration.}
The objective combines mean squared PDE, initial-condition, surface-flux, and symmetry residuals:
\begin{equation}
 \mathcal L=\mathcal L_{\mathrm{PDE}}
 +4\mathcal L_{\mathrm{IC}}
 +\mathcal L_{\mathrm{BC}}
 +\mathcal L_{\mathrm{sym}}.
\end{equation}
At each update, the sampler draws 2048 interior points, 1024 initial-condition points, 256 surface-boundary points, and 256 symmetry points. Time progress and radial position are uniformly sampled within their respective domains; the relative flux is log-uniform on \([0.02,15]\). The time-band expansion factor is 1.1. The batch-normalization statistics are calibrated using 500 batches and then fixed, while the affine scale and offset remain trainable; the normalization stabilizer is \(10^{-3}\).

Both networks are trained using Adam~\cite{kingma2014adam} for 45,000 updates per electrode, with \(\beta_1=0.9\), \(\beta_2=0.999\), and \(\epsilon=10^{-7}\). The learning rate is \(10^{-3}\) through optimizerPACK iteration 22,500 and \(3\times10^{-4}\) for the remaining updates.

\paragraph{Training time and hardware.}
The computer has an NVIDIA GeForce RTX 3060 Laptop GPU. Training takes approximately one hour for each electrode network. Numerical comparison errors are reported in Table~\ref{tab:full_spm_sweep}.

\subsection{ Registered GrSi/NMC811 physical parameters}
\label{supp:physical_parameters}

Table~\ref{tab:registered_parameters} lists the shared parameterization used by the SPM-PINN surrogate and the finite-volume solver. Baseline material parameters and tabulated electrode OCP data were obtained from the \texttt{PINN-SPM-fast-prototyping} GitHub repository\footnote{CIDETEC Energy Storage, \texttt{PINN-SPM-fast prototyping}.\url{https://github.com/cidetec-energy-storage/PINN-SPM-fast-prototyping}}.The positive active-material density \(\rho_p\), cell mass conversion factor \(\alpha_{\mathrm{cell}}\), lower cutoff voltage \(V_{\mathrm{cut}}\), and normalized inner cutoffs \(\rho_{\min,p}\) and \(\rho_{\min,n}\) were specified in this study. Paired values are listed in positive/negative electrode order.

\begin{table}[!htb]
\centering
\caption{Physical and geometric parameters for the registered
GrSi/NMC811 cell at \(298.15\,\mathrm{K}\).}
\label{tab:registered_parameters}
\small
\setlength{\tabcolsep}{4pt}
\renewcommand{\arraystretch}{1.25}
\begin{tabularx}{\linewidth}{@{}
    >{\raggedright\arraybackslash}p{0.29\linewidth}
    >{\raggedright\arraybackslash}p{0.13\linewidth}
    >{\raggedright\arraybackslash}p{0.26\linewidth}
    >{\raggedright\arraybackslash}X
    @{}}
\toprule
Parameter & Symbol & Value & Unit \\
\midrule
Positive electrode thickness & \(L_p\) &
\(7.00\times10^{-5}\) & \(\mathrm{m}\) \\
Negative electrode thickness & \(L_n\) &
\(1.10\times10^{-4}\) & \(\mathrm{m}\) \\
Positive active volume fraction & \(\epsilon_{s,p}\) &
0.524 & -- \\
Negative active volume fraction & \(\epsilon_{s,n}\) &
0.400 & -- \\
Baseline particle radius (pos./neg.) & \(R_{s,p},R_{s,n}\) &
\((5.34,\,8.21)\times10^{-6}\) & \(\mathrm{m}\) \\
Solid diffusivity (pos./neg.) & \(D_{s,p},D_{s,n}\) &
\((1.00,\,4.00)\times10^{-14}\) & \(\mathrm{m^2\,s^{-1}}\) \\
Max. solid concentration (pos./neg.) &
\parbox[t]{\linewidth}{\(c_{s,\max,p},\)\\\(c_{s,\max,n}\)} &
\(50060,\ 35000\) & \(\mathrm{mol\,m^{-3}}\) \\
Initial stoichiometry (pos./neg.) & \(x_{0,p},x_{0,n}\) &
\(0.320,\ 0.880\) & -- \\
Reaction rate constant (pos./neg.) & \(k_p,k_n\) &
\((1.00,\,1.00)\times10^{-11}\) &
\(\mathrm{m^{5/2}\,mol^{-1/2}\,s^{-1}}\) \\
Electrolyte concentration & \(c_e\) &
1000 & \(\mathrm{mol\,m^{-3}}\) \\
Positive active-material density & \(\rho_p\) &
4900 & \(\mathrm{kg\,m^{-3}}\) \\
Cell mass conversion factor & \(\alpha_{\mathrm{cell}}\) &
0.42 & -- \\
Lower cutoff voltage & \(V_{\mathrm{cut}}\) &
2.8 & \(\mathrm{V}\) \\
Normalized inner cutoff (pos./neg.) & \(\rho_{\min,p},\rho_{\min,n}\) &
\(0.0374532,\ 0.0243605\) & -- \\
\bottomrule
\end{tabularx}
\end{table}

\subsection{Complete 15-condition SPM-PINN numerical sweep}
\label{supp:complete_sweep}

Both electrode radii are multiplied by the stated factor. Paired entries give PINN/FVM values. The voltage-error window and the independent cutoff calculations are evaluated using the same protocol for both methods. Voltage errors use common times with \(x_{n,s}^{\mathrm{FVM}}\geq0.02\), \(x_{p,s}^{\mathrm{FVM}}\leq0.99\), and finite voltages. Each method's capacity uses its own interpolated cutoff time; energy uses the arithmetic mean of valid original samples up to that time.

\begin{table}[H]
\centering
\caption{Full numerical comparison for 15 operating points with
400 finite volumes per electrode, a \(2.8\,\mathrm{V}\) cutoff, and
\(\alpha_{\mathrm{cell}}=0.42\). Capacity is normalized by positive
active-material mass; energy uses the converted cell basis.}
\label{tab:full_spm_sweep}
\small
\setlength{\tabcolsep}{3pt}
\renewcommand{\arraystretch}{1.2}
\begin{tabular}{@{}rrrrrrrr@{}}
\toprule
Rate & Radius & RMS & Max. & Points & Capacity & Energy & Rel. gap\\
(C) & factor & (mV) & (mV) & & (\(\mathrm{mAh/g}\)) &
(\(\mathrm{Wh/kg}\)) & \\
\midrule
0.2 & 0.5 & 104.3 & 427.0 & 90 & 191.7/180.6 & 296.1/275.6 & +7.45\% \\
0.2 & 0.7 & 105.9 & 459.4 & 90 & 191.0/179.9 & 294.1/274.5 & +7.13\% \\
0.2 & 1.0 & 95.1 & 367.9 & 89 & 189.1/178.7 & 290.4/271.6 & +6.92\% \\
0.2 & 1.5 & 86.5 & 363.0 & 88 & 185.2/176.3 & 282.7/266.5 & +6.08\% \\
0.2 & 2.0 & 81.4 & 409.9 & 87 & 180.3/172.7 & 273.2/260.0 & +5.06\% \\
\addlinespace
1 & 0.5 & 97.7 & 410.0 & 89 & 187.3/177.1 & 284.6/266.4 & +6.83\% \\
1 & 0.7 & 88.7 & 395.6 & 88 & 183.2/174.3 & 276.3/260.3 & +6.16\% \\
1 & 1.0 & 73.8 & 377.2 & 86 & 175.6/169.2 & 262.0/250.7 & +4.54\% \\
1 & 1.5 & 32.9 & 172.5 & 80 & 160.3/157.9 & 234.8/230.4 & +1.90\% \\
1 & 2.0 & 7.6 & 42.5 & 73 & 143.4/143.0 & 206.5/206.4 & +0.05\% \\
\addlinespace
3 & 0.5 & 81.4 & 389.1 & 87 & 177.6/170.1 & 263.2/249.7 & +5.39\% \\
3 & 0.7 & 59.6 & 321.2 & 84 & 167.8/163.0 & 245.4/237.0 & +3.53\% \\
3 & 1.0 & 17.6 & 84.1 & 77 & 150.9/149.8 & 216.6/214.3 & +1.04\% \\
3 & 1.5 & 48.4 & 241.1 & 61 & 117.4/119.9 & 164.2/168.3 & -2.45\% \\
3 & 2.0 & 109.0 & 433.7 & 44 & 83.9/89.3 & 115.1/123.9 & -7.11\% \\
\bottomrule
\end{tabular}
\end{table}

\subsection{Summary of archived design tasks and LRMO test matrix}\label{sec:supp_cases}
Table~\ref{tab:supp_cases} summarizes the five archived tasks discussed in Section~\ref{sec:case}, including user-locked constraints, triggered \texttt{RelationEngine} (\texttt{C1--C7}) and Reviewer outcomes, model-scope routing, and remaining experimental questions.

\begin{table}[htbp]
\centering\footnotesize
\setlength{\tabcolsep}{4pt}
\renewcommand{\arraystretch}{1.25}
\caption{Summary of the five archived design tasks, screening and review outcomes, and unresolved experimental questions. All five chemistries lie outside the registered GrSi/NMC811 SPM-PINN envelope and route to parameter extraction and experimental planning.}
\label{tab:supp_cases}
\begin{tabularx}{\linewidth}{@{}l p{0.14\linewidth} p{0.25\linewidth} p{0.27\linewidth} X@{}}
\toprule
Task & Target & Candidate configuration & Screening / Review outcome & Unresolved question \\
\midrule
T1 & 420 Wh/kg liquid Li-metal (\texttt{c45fffbe}) & Single-crystal high-Ni NCM ($4.2\,\mathrm{mAh\,cm^{-2}}$; LRMO backup) $\parallel$ $\mathrm{Cu_3N}$/Cu quasi-anode-free or thin Li ($N/P\le 1.1$) $|$ fluorinated LHCE (\texttt{LiFSI--6FDMH/DME} or \texttt{DME/BTFE} + FEC) & Passed \texttt{RelationEngine} (\texttt{C6} $\ge 400$ Wh/kg screen, no violations); Reviewer flagged unresolved \texttt{para-} IDs and unverified passive-mass defaults (foils, $9$--$12\,\mu\mathrm{m}$ separator, $E/C\le 2.0\,\mathrm{g\,Ah^{-1}}$). & Closing full-cell inactive-mass budget while sustaining $\ge 99.94\%$ Li-plating CE and lean-electrolyte wetting at $4.2\,\mathrm{mAh\,cm^{-2}}$. \\
\addlinespace
T2 & 450 Wh/kg liquid Li-metal (\texttt{f8d3692c}) & High-loading NCM811 ($4.0$--$4.5\,\mathrm{mAh\,cm^{-2}}$) $\parallel$ $20\,\mu\mathrm{m}$ surface-reinforced thin Li ($N/P\approx 1.0$) $|$ fluorinated \texttt{LiFSI}-based LHCE (\texttt{DME/TTE}) & Passed \texttt{RelationEngine} (\texttt{C6} energy check, no violations); Reviewer corrected cathode mass-fraction ($61\%$ vs.\ $55\%$) and $350$-cycle CE ($99.94\%$ vs.\ $99.6\%$) math, and flagged $\mathrm{LiFePO_4}$/symmetric-cell host extrapolations. & Coupled $\ge 4.35$ V CEI/SEI degradation, separator wetting, and pouch-cell cycling under simultaneous $N/P\le 1$ and $E/C\le 3\,\mathrm{g\,Ah^{-1}}$. \\
\addlinespace
T3 & 500 Wh/kg frontier Li-metal (\texttt{f82ef3c0}) & Ultra-high-loading NCM811 ($\sim 5\,\mathrm{mAh\,cm^{-2}}$) $\parallel$ anode-free $\mathrm{Cu_3N@Cu}$ or RASEI-modified ultra-thin Li $|$ LHCE + FEC ($\sim 488$ Wh/kg modeled mass budget) & Triggered \texttt{C7} frontier flag ($\ge 500$ Wh/kg, retained without hard rejection); Reviewer removed unbacked citations ($426$ Wh/kg baseline, \texttt{C@ZnO} host) and bounded claims to RASEI-Li evidence and mass constraints. & Trade-off between $500$ Wh/kg mass budget ($E/C\le 0.9$--$2.0\,\mathrm{g\,Ah^{-1}}$, near-zero excess Li) and pouch-cell cycle life, swelling, and ARC thermal safety. \\
\addlinespace
T4 & LRMO $\ge 140$ mAh/g at 5C (\texttt{20e18ca2}) & User-locked $\mathrm{Li_{1.18}K_{0.02}Ni_{0.2}Mn_{0.6}O_{1.98}F_{0.02}}$ $\parallel$ Li foil $|$ user-locked $1$ M $\mathrm{LiPF_6}$ in EC/DMC ($1{:}1$ v/v; optional FEC/LiDFOB or artificial-SEI control routes) & High-voltage carbonate, Li-metal interface, and Mn-dissolution advisories (\texttt{C1}/\texttt{C2}/\texttt{C3}/\texttt{C5}); Reviewer caught unauthorized edits to the locked EC/DMC baseline (demoting additives to optional controls) and LCO/$1$--$2$C extrapolations. & Deconvolving the 5C rate bottleneck across bulk cathode $\mathrm{Li^+}$ transport (GITT), Li-metal plating polarization (symmetric cells), and $>4.7$ V carbonate oxidation (LSV). \\
\addlinespace
T5 & Co-free LRMO co-doping (\texttt{0bf069fa}) & $\mathrm{Li_{1.2}Mn_{0.6}Ni_{0.2}O_2}$ with researcher-specified Zn--Na (rank~1: $\mathrm{Li_{1.17}Na_{0.03}}$\allowbreak$\mathrm{Mn_{0.60}Ni_{0.17}Zn_{0.03}O_2}$) and Cu--Na vs.\ pristine, K/F, and Na-only controls $\parallel$ $50\,\mu\mathrm{m}$ Li foil $|$ locked $1$ M $\mathrm{LiPF_6}$ EC/DMC ($1{:}1$ v/v) & \texttt{REVIEWED\_WITH\_ISSUES}; passed \texttt{C1}/\texttt{C3} checks and logged \texttt{C5} Mn-dissolution audit note; Reviewer flagged Co-containing Na reference mismatch, $\mathrm{Zn^{2+}}$ redox dilution, dopant-fraction denominator ambiguity, and unverified $<5$ mAh/g $\mathrm{O_2}$ target. & Controlled CR2032 coin-cell testing ($2.0$--$4.8$ V, $0.1$--$5$C, $1$C/$200$-cycle retention $>74\%$ at $1\mathrm{C}=250$ mA/g), Rietveld XRD ($c$-axis), XPS, GITT $D_s$, and direct DEMS/OEMS $\mathrm{O_2}$ quantification. \\
\bottomrule
\end{tabularx}
\end{table}

\end{document}